%% file: main.tex
\documentclass[11pt,letter]{article}
\usepackage{auxlib}
\pdfoutput=1 

\newcommand{\LP}{\mathrm{LP}}
\newcommand{\ind}{\mathbf{1}}

\usepackage[numbers,sort&compress]{natbib} 

\usepackage{booktabs}

\usepackage{comment}

\title{Approximation Algorithms for Facility Activation Sequencing}
\author{%
  Minming Li$^{\dagger}$,
  Xiaoyu Sheng$^{\ddagger}$,
  Lezhi Zhang$^{\dagger}$,
  and Ruilong Zhang$^{\ddagger}$\\
  \parbox[t]{0.95\textwidth}{%
    \centering
    \fontsize{10.5}{13.5}\selectfont
    $^{\dagger}$\,Department of Computer Science,
    City University of Hong Kong\\
    $^{\ddagger}$\,Department of Computer Science,
    City University of Hong Kong (Dongguan)\\
    \texttt{minming.li@cityu.edu.hk},~\texttt{xiaoyu.sheng@cityu-dg.edu.cn}\\
    \texttt{lezhzhang2-c@my.cityu.edu.hk},~
    \texttt{ruilong.zhang@cityu-dg.edu.cn}%
  }%
}
\date{June 2026}

\begin{document}

\maketitle

\begin{abstract}
\input{00-abstract}
\end{abstract}
\newpage

\input{10-intro}
\input{20-preliminaries}
\input{30-min-max}

\input{40-min-sum}

\input{50-hardness}
\input{60-conclusion}

\newpage
\clearpage
\bibliographystyle{alpha}
\bibliography{main}

\appendix
\crefalias{section}{appendix}
\crefname{appendix}{Appendix}{Appendices}
\Crefname{appendix}{Appendix}{Appendices}
\input{70-appendix}

\end{document}

%% file: 00-abstract.tex
We study a facility-activation sequencing (FAS) problem at the interface of scheduling and facility location, in which facilities cannot be made available simultaneously and must instead be activated sequentially. Each facility $j$ has a building time (or processing time) $p_j$, and a schedule is an ordering of facilities that determines the completion time $C_j$ at which $j$ becomes active.  Each agent $i$ has a waiting penalty rate $d_{ij}$ for facility $j$, reflecting how costly it is for agent $i$ to wait for that particular facility.  Thus assigning agent $i$ to facility $j$ after it opens incurs a connection-delay cost $d_{ij}C_j$, and the cost of agent $i$ under a schedule is $\min_j d_{ij}C_j$.  This model combines the assignment structure of facility location with the completion-time structure of single-machine scheduling.

We consider two natural objectives. The min-max version of FAS (MM-FAS) minimizes the highest individual connection-delay cost, whereas the min-sum version (MS-FAS) minimizes the total connection-delay cost over all agents. For the min-max objective, we give a randomized $O(\log n)$-approximation using a radius-feasibility relaxation and phase-wise weighted pipage rounding. For the min-sum objective, we give, for every fixed $\eta>0$, a randomized polynomial-time $(3+2\sqrt 2+\eta)$-approximation. The algorithm is based on a cost-threshold linear relaxation and a logarithmic-kernel rounding scheme that propagates early fractional completion mass to all later times with logarithmic accumulation, while controlling the expected processing load. 
We further show that the two objectives inherit the hardness barriers of Set Cover and Min-Sum Set Cover, respectively. Unless $\PP=\NP$, MM-FAS is $\Omega(\log n)$-hard to approximate, while MS-FAS admits no polynomial-time $(4-\varepsilon)$-approximation for any fixed $\varepsilon>0$.

%% file: 10-intro.tex
\section{Introduction}

Facility location is a central model for assigning agents to service facilities.  In its classical static form, a planner decides which facilities are open, and each agent connects to one of the open facilities according to a pairwise connection cost~\cite{ShmoysTardosAardal1997}.  Many deployment problems, however, have an additional temporal constraint: facilities cannot all be built, deployed, or activated at once.  A public agency may have only one construction crew, a company may have a limited deployment pipeline, or an infrastructure planner may need to activate service sites sequentially because of capital or operational constraints.  Multi-period and incremental facility-location models similarly decide which facilities to open at successive stages~\cite{AlbaredaSambolaEtAl2009}, while minimum-latency facility location combines client assignment with facilities that are sequentially activated along a route~\cite{ChakrabartySwamy2016}.  In such settings, the planner does not merely choose a set of facilities; it must decide the order in which candidate facilities become available.

The sequence matters because agents do not value all sites equally.  
We focus on homogeneous facilities that provide the same basic service, so every agent can in principle be served by any facility.  
Even so, agents may prefer different sites because of travel distance, transit access, accessibility, or how well a location fits their daily routines and needs.  
An agent would like a favorite facility to open early, but may instead use a less-preferred facility if it opens sufficiently sooner.  
Since advancing one facility necessarily postpones others, a sequence that benefits one group may impose longer waits or less convenient service on another.  
The planner must therefore choose a common activation sequence that balances heterogeneous preferences with waiting time across all agents.

This kind of trade-off shows up during phased deployments of public services.  
A public authority may roll out electric-vehicle charging stations site by site; multi-period location models have been used to plan such gradual deployments on road networks~\cite{ChungKwon2015}.  Drivers can charge at any compatible station, but prefer sites near home, work, or their regular routes, where excessive detours can be avoided~\cite{FunkeNusserStorandt2016}.  A health authority may likewise preselect the order in which primary-health centers are activated as doctors become available~\cite{VatsaJayaswal2016}; residents can receive the same basic service at different centers, yet differ in travel time, transit access, and accessibility.  Because limited crews, budgets, or specialized personnel prevent all sites from becoming available simultaneously, an agent whose preferred site is scheduled late must either travel to an earlier but less convenient site or wait. Thus, even when the eventual set of facilities is fixed, the activation sequence determines how access and delay are distributed.

This paper investigates this trade-off, where we use a cumulative objective to capture it.  
We are given a set $\mathcal F$ of facilities and a set $\mathcal A$ of agents.  Each facility $j\in\mathcal F$ requires building time $p_j>0$, and a schedule determines its completion time $C_j$.  Each agent $i$ has a facility-dependent waiting penalty rate $d_{ij}$ for facility $j$. This rate represents the marginal cost to agent $i$ of waiting for facility $j$ and may incorporate factors such as distance, accessibility, quality of service, urgency, demand intensity, or suitability. We do not assume any metric structure on these rates.

If agent $i$ is ultimately served by facility $j$, it waits until time $C_j$.  During this waiting period it incurs penalty at rate $d_{ij}$, so its accumulated delay cost is $ \int_0^{C_j} d_{ij}\,dt = d_{ij}C_j.$ A smaller value of $d_{ij}$ means that facility $j$ is a better match for agent $i$, so the agent may be willing to wait longer for it.  A larger value means that $j$ is less suitable for $i$, and therefore it is useful only if it opens sufficiently early. This product captures the idea that later access to a less suitable facility is especially undesirable. It is the same principle underlying weighted completion-time scheduling~\cite{Smith1956}, where a job with weight $w$ completed at time $C$ contributes $wC$. The difference is that here the rate is not attached only to
the scheduled object. It depends on both the agent and the facility, as in facility-location models. Under a schedule $\pi$, agent $i$ chooses the facility that gives the best tradeoff between waiting time and facility suitability, and its cost is $ c_i(\pi)=\min_{j\in\mathcal F} d_{ij}C_j^\pi.$ For example, consider cargo awaiting inspection at a collection of depots. A single inspection team processes the depots one at a time. Each depot $j$ requires a fixed inspection time $p_j$. Cargo $i$ stored at depot $j$ from time zero can be shipped when the depot's inspection finishes at $C_j$. Until then, it incurs a daily cost $d_{ij}$, reflecting the depot's storage charge for that cargo and the daily loss from delayed delivery. The total cost is therefore $d_{ij}C_j$. The planner decides the inspection order, and each cargo owner chooses the depot minimizing this cost under that order.

Thus our model preserves the agent-facility assignment structure of facility location, but replaces the static connection cost by a connection-delay cost whose time component is determined by a scheduling decision. The problem is therefore a hybrid of facility assignment and scheduling: facilities have processing times and completion times, while agents choose among them according to heterogeneous pairwise rates.

This cumulative, multiplicative formulation has three natural advantages over alternative measurements of the trade-off between waiting time and agents' facility preferences, such as an additive cost $\alpha a_{ij}+\gamma C_j^\pi$, where $a_{ij}$ is a one-time mismatch cost.  First, once facility preference is expressed as a waiting-penalty rate, $d_{ij}$ directly determines the marginal cost of waiting for facility $j$, so no separate parameter is needed to calibrate a mismatch cost against time. Second, our multiplicative formulation allows a better match to justify a proportionally longer wait. By contrast, in an additive model, a better match justifies only a fixed amount of extra waiting, regardless of the original waiting time. Third, the formulation is scale-free in the following sense: if all processing times are multiplied by $\mu>0$ and all waiting-penalty rates by $\lambda>0$, then every completion time is multiplied by $\mu$ and every agent cost $c_i(\pi)$ by the common factor $\lambda\mu$.  Hence the facilities chosen by the agents and the optimal activation sequences are unchanged.  We discuss alternative measurements and their modeling implications in \cref{sec:othermeasure}.

We study two objective functions. 
The fairness criterion (min-max) minimizes
\[
    \max_{i\in\mathcal A} c_i(\pi)
    = \max_{i\in\mathcal A}\min_{j\in\mathcal F} d_{ij}C_j^\pi,
\]
which ensures that no agent suffers too large a delay cost. 
The aggregate efficiency objective (min-sum) minimizes
\[
    \sum_{i\in\mathcal A} c_i(\pi)
    = \sum_{i\in\mathcal A}\min_{j\in\mathcal F} d_{ij}C_j^\pi,
\]
which minimizes total connection-delay cost. The same activation sequence is evaluated for all agents, but the two objectives capture different global goals.

The model also naturally connects to costed ordering-covering problems. Suppose that the rates $d_{ij}$ take two sufficiently separated values, distinguishing facility-agent pairs that satisfy a binary covering relation from those that do not. With arbitrary processing times $p_j$, the min-max objective then recovers Weighted Set Cover~\cite{Chvatal1979SetCover}, while the min-sum objective recovers Pipelined Set Cover~\cite{MunagalaBabuMotwaniWidom2005},  in which each agent incurs the cumulative processing time through the first facility that covers it. When all processing times are unit, the Weighted Set Cover and Pipelined Set Cover reduce to Set Cover and Min-Sum Set Cover, respectively~\cite{Chvatal1979SetCover,FeigeLovaszTetali2004MSSC}. Broader ranking models also seek a common ordering that minimizes aggregate or worst-agent cover times~\cite{AzarGamzu2011,ChenImMoseleyXuZhang2023}. Thus, FAS can be viewed as a quantitative ordering-covering model in which a static binary coverage relation is replaced by heterogeneous, pair-dependent waiting-penalty rates. We summarize these related problems in \cref{tab:special-case-landscape}.
\begin{table}[tbp]
\centering
\caption{Classical covering problems obtained as special cases of FAS. Two-level rates assign one value to covering agent-facility pairs and a sufficiently larger value to noncovering pairs.}
\label{tab:special-case-landscape}
\small
\renewcommand{\arraystretch}{1.15}
\begin{tabular}{@{}ll@{}}
\toprule
\textbf{Restriction} & \textbf{Resulting problem} \\
\midrule
$p_j=1$, two-level rates $d_{ij}$, min-max
    & Set Cover \\
Arbitrary $p_j$, two-level rates $d_{ij}$, min-max
    & Weighted Set Cover \\
$p_j=1$, two-level rates $d_{ij}$, min-sum
    & Min-Sum Set Cover \\
Arbitrary $p_j$, two-level rates $d_{ij}$, min-sum
    & Pipelined Set Cover \\
\bottomrule
\end{tabular}
\end{table}

\subsection{Our Results and Techniques}
We use different LP relaxations and rounding schemes for the two objectives, but both algorithms build on the same key observation. Because the cost of agent $i\in\mathcal A$ is
$\min_{j\in\mathcal F} d_{ij}C_j^\pi$,
the agent needs only one suitable facility to become available sufficiently early. For any cost threshold $\tau$, facility $j$ serves agent $i$ within cost $\tau$ exactly when it is completed by the pair-specific deadline $\tau/d_{ij}$. For the min-max objective, we apply this observation to a single candidate cost threshold $R$ and identify the facility-time pairs capable of serving each agent within that cost. For the min-sum objective, we apply it over all cost thresholds and measure the area under each agent's fractional uncovered curve. The two rounding schemes then amplify or transform the fractional coverage in their respective relaxations so that the probability that an agent misses every facility capable of serving it decreases exponentially with the accumulated fractional coverage. Their treatment of time, however, is different. The min-max algorithm rounds facilities phase by phase on a geometric grid, whereas the min-sum algorithm applies a global kernel transformation and uses a geometric grid only to obtain a finite implementation. In both cases, the rounding must simultaneously create sufficient coverage for the agents and control the processing load induced by the rounded facilities.

\paragraph{Main Result 1 (\cref{thm:mm-main}).} 
For the fairness objective (i.e., min-max), there is a randomized polynomial-time algorithm that achieves an $O(\log n)$-approximation.

Our approach starts from a radius-feasibility relaxation. We fix a candidate cost threshold $R$, which we call the radius, and partition the time horizon into geometric time buckets. The LP asks whether every agent can be fractionally assigned to facility-bucket pairs whose cost is at most $R$, while respecting the scheduling constraints. We then round the LP solution phase by phase.
In each phase, we apply a weighted pipage-rounding subroutine to unscheduled facilities, proposed by~Gandhi, Khuller, Parthasarathy, and Srinivasan~\cite{jacm/GandhiKPS06}. 
This subroutine preserves marginal probabilities, controls the processing load selected in the phase, and gives a negative-correlation property, as proved by Li, Xu, Yang, and Zhang~\cite{ijcai/Li0Y025}. 
These properties imply that the
probability that a fixed agent misses all facilities that can serve it within the target radius is at most $e^{-\lambda}$. 
Choosing
$\lambda=\Theta(\ln n)$ and applying a union bound ensures that all agents are simultaneously satisfied with high probability.
This yields the stated $O(\log n)$ approximation.

\paragraph{Main Result 2. (\cref{thm:minsum-algo}).}
For the efficiency objective (i.e., min-sum), there is a randomized polynomial-time algorithm that achieves a $(3+2\sqrt{2}+\eta)$-approximation for any $\eta>0$.

We can still use the same algorithm as for the min-max objective to get an $O(1)$-approximation for the min-sum objective.
Specifically, by optimizing the choice of parameters, the algorithm only obtains a $12.585$-approximation; see \cref{app:1258-approx}.
But we can improve the ratio to $(3+2\sqrt{2}+\eta)$, for any $\eta>0$, using the kernel transformation technique proposed by Bansal, Batra, Farhadi and Tetali~\cite{BansalBatraFarhadiTetali2021}. Specifically, if $X_j(t)$ is the fractional extent to which facility $j$ is completed by time $t$, we define a kernel-transformed cumulative curve\footnote{This is the
cumulative continuous-time analogue of the discrete kernel
$K(t,t')=(\beta/t)\mathbf 1[t'\le t]$ used in \cite{BansalBatraFarhadiTetali2021}. Indeed, if one wrote the LP in terms of an
exact-time density $x_j(s)$, so that $X_j(t)=\int_0^t x_j(s)\,ds$, then the
transformed exact-time density would be $z_j(t)=(\beta/t)X_j(t)$. Hence the
transformed cumulative mass would be
$\int_0^t z_j(s)\,ds=\beta\int_0^t X_j(s)/s\,ds$.}
\begin{equation*}
\hat{Z}_j(t)
=
\beta \int_0^t \frac{X_j(s)}{s}\, ds,
\end{equation*}
truncate it at one, and sample an independent tentative time from the
resulting distribution. Facilities are then ordered by increasing tentative
time. The kernel has two complementary effects: First, it spreads early fractional mass to later tentative times with logarithmic accumulation, since $\int_a^b \frac{ds}{s}=\log(b/a)$. Second, it controls the expected total processing load of facilities whose tentative times are at most $t$ by $\beta t$. The analysis separates the loss into a tentative-cost bound and a tentative-to-real conversion bound. Optimizing the amplification parameter gives the factor $3+2\sqrt{2}$ for the continuous relaxation, and a geometric discretization yields the stated polynomial-time guarantee with an arbitrarily small additional loss; see \cref{app:discretization}.

\paragraph{Main Results 3. (\cref{thm:hardness-minmax}, \ref{thm:hardness-minsum}).}
Unless $\PP=\NP$, MM-FAS is $\Omega(\log n)$-hard to approximate, while MS-FAS admits no polynomial-time $(4-\varepsilon)$-approximation for any fixed $\varepsilon>0$.

We show that both objectives inherit hardness from classical covering problems. The reductions use unit processing times and two sufficiently separated values of $d_{ij}$: a small value for covering pairs and a large value for noncovering pairs. Under this construction, the min-max objective recovers Set Cover, so the logarithmic inapproximability of Set Cover transfers to MM-FAS~\cite{Feige1998SetCover,Moshkovitz2015SetCover}. The min-sum objective recovers Min-Sum Set Cover, so the $(4-\varepsilon)$ inapproximability result of Feige, Lovász, and Tetali transfers to MS-FAS~\cite{FeigeLovaszTetali2004MSSC}.

\subsection{Related Work}

\paragraph{Facility Location with Sequential Activation.}
Dynamic and incremental facility-location models also make facilities available progressively.  In the progressive $p$-median problem, facilities are built one at a time at prescribed epochs and customers use the closest facility currently available~\cite{Drezner1995ProgressivePMedian}.  Multi-period incremental service location instead chooses facility openings and customer assignments in discrete periods, subject to period-by-period coverage requirements~\cite{AlbaredaSambolaEtAl2009}.  A related algorithmic line constructs nested solutions that approximate an appropriate static optimum at every cardinality~\cite{LinNagarajanRajaramanWilliamson2010}, or joint opening-and-service sequences whose customer prefixes have uniformly bounded cost~\cite{ArulselvanMaurerSkutella2015}; these models evaluate the quality of each partial solution rather than charging customers for facility completion times.  In healthcare planning, Vatsa and Jayaswal precommit an activation sequence for primary-health centers when the number of available doctors is uncertain~\cite{VatsaJayaswal2016}.  Closest to our temporal assignment viewpoint, the minimum-latency uncapacitated facility-location problem of Chakrabarty and Swamy opens a subset of facilities, activates them along a depot-rooted route, and charges additive opening, connection, and client-latency costs~\cite{ChakrabartySwamy2016}.  In contrast, FAS schedules all facilities, with arbitrary building times, on a single nonpreemptive resource; after the sequence is fixed, each agent chooses the facility minimizing the pair-dependent product $d_{ij}C_j$.

\paragraph{Weighted Total Completion Time.}
The scheduling component of FAS is rooted in single-machine completion-time optimization.  In the classical $1\|\sum_j w_jC_j$ problem, every job has one fixed weight, and Smith's rule orders jobs by nondecreasing $p_j/w_j$~\cite{Smith1956}.  For max-type objectives, Lawler studied $1\mid\mathrm{prec}\mid\max_j f_j(C_j)$ with job-specific nondecreasing cost functions~\cite{Lawler1973SingleMachine}, while LP-guided list scheduling became a central approximation technique for weighted completion-time problems with additional constraints~\cite{HallSchulzShmoysWein1997}.  More general min-sum single-machine models allow each job to have an arbitrary nondecreasing cost $f_j(C_j)$~\cite{CheungMestreShmoysVerschae2017}.  A separate multi-agent scheduling literature considers agents with distinct job sets that compete for a common processing resource and evaluate the completion times of their own jobs~\cite{AgnetisMirchandaniPacciarelliPacifici2004}.  FAS retains a common nonpreemptive single resource, but its objective is not separable by facility: every agent evaluates every facility, and the facility determining an agent's cost is endogenous to the sequence through $\min_j d_{ij}C_j$.  Consequently, no fixed weight or completion-cost function can be attached to a facility independently of the agents.

\paragraph{Set Cover, Pipelined Set Cover, and Min-Sum Set Cover.}
Set Cover has a tight logarithmic approximation threshold. The greedy analysis goes back to Chv'atal~\cite{Chvatal1979SetCover}; Feige established a near-tight hardness threshold under a slightly superpolynomial-time assumption~\cite{Feige1998SetCover}. Moshkovitz, using the parallel-repetition theorem of Dinur and Steurer, subsequently established the corresponding hardness under the standard assumption that $\PP\ne\NP$~\cite{Moshkovitz2015SetCover,DinurSteurer2014}. Weighted Set Cover generalizes the problem by assigning a positive cost to each set.

Pipelined Set Cover orders sets with arbitrary processing costs and charges each element the cumulative processing cost through the first set that covers it. Munagala, Babu, Motwani, and Widom introduced this problem and proved that natural greedy and local-search algorithms achieve factor $4$-approximations~\cite{MunagalaBabuMotwaniWidom2005}. Min-Sum Set Cover (MSSC) is the unit-processing-time special case of Pipelined Set Cover: it orders all sets and charges each element the position of the first set that covers it. Feige, Lov'asz, and Tetali proved a factor-$4$ approximation and matching $(4-\varepsilon)$-hardness for MSSC~\cite{FeigeLovaszTetali2004MSSC}. Happach and Schulz make the connection between MSSC and single-machine scheduling explicit through Sidney decompositions and bipartite OR-precedence constraints~\cite{HappachSchulz2024}. Generalized MSSC introduces multi-hit covering requirements and has motivated LP-based kernel rounding~\cite{BansalBatraFarhadiTetali2021}, while submodular ranking replaces binary coverage by the time at which a monotone submodular function reaches its threshold, under aggregate~\cite{AzarGamzu2011} or min-max fairness objectives~\cite{ChenImMoseleyXuZhang2023}.

With two-level waiting-penalty rates, MM-FAS and MS-FAS contain Weighted Set Cover and Pipelined Set Cover, respectively; when processing times are unit, they recover Set Cover and MSSC. In general, FAS replaces the static binary covering relation in these problems with quantitative, pair-dependent rates, so the usefulness of a facility to an agent depends jointly on its identity and its completion time.

\subsection{Roadmap}
The remainder of the paper is organized as follows. \cref{sec_pre} gives the formal model, notation, and conventions used throughout the paper. \cref{sec_mm} presents the radius-feasibility relaxation and phase-wise weighted pipage-rounding algorithm for the min-max objective. \cref{sec:ms} presents the threshold relaxation, kernel-rounding algorithm, and analysis for the min-sum objective. \cref{sec_hardness} proves the hardness results through reductions from Set Cover and Min-Sum Set Cover. \cref{sec_conclusion} concludes with directions for future work.

%% file: 20-preliminaries.tex
\section{Preliminaries}\label{sec_pre}

We now define the model formally.  Let $\mathcal F$ be a finite set of facilities and $\mathcal A$ a finite set of agents, with $m=|\mathcal F|$ and $n=|\mathcal A|$.  Each facility $j\in\mathcal F$ has a processing time $p_j>0$.  Facilities are activated nonpreemptively, one at a time, by a single construction or deployment resource.  Since all objective functions considered in this paper are nondecreasing in facility completion times, idle time is never useful.  Thus a schedule can be identified with a permutation $\pi$ of $\mathcal F$.

Given an ordering $\pi$ over facilities, the completion time of facility $j$ is
\[
    C_j^\pi = \sum_{h:\, h\preceq_\pi j} p_h,
\]
where $h\preceq_\pi j$ means that $h$ appears no later than $j$ in the ordering.  We write $ P = \sum_{j\in\mathcal F}p_j$ for the total processing time.

Each pair $(i,j)\in\mathcal A\times\mathcal F$ has a \emph{waiting penalty rate} $d_{ij}\ge 0$, interpreted as the marginal cost to agent $i$ of waiting for facility $j$. A smaller value of $d_{ij}$ indicates that facility $j$ is a more suitable or preferred facility for agent $i$; larger values indicate that waiting for $j$ is more costly. We treat $d_{ij}$ as an arbitrary nonnegative value.

If facility $j$ is completed at time $C_j^\pi$, assigning agent $i$ to facility $j$ incurs a connection-delay cost $d_{ij}C_j^\pi$.  Agent $i$ chooses the facility that minimizes this cost, so its cost under ordering $\pi$ is
\[
    c_i(\pi)=\min_{j\in\mathcal F} d_{ij}C_j^\pi .
\]
A feasible solution specifies a single ordering of facilities, and each agent is evaluated according to the best facility under that ordering.  We study the following two optimization problems, which capture fairness and aggregate efficiency, respectively.
\begin{definition}[Min-Max Facility Activation Sequencing]
The \emph{Min-Max Facility Activation Sequencing} problem, denoted MM-FAS, is
\[
    \min_{\pi} \max_{i\in\mathcal A} c_i(\pi)
    =
    \min_{\pi} \max_{i\in\mathcal A}\min_{j\in\mathcal F} d_{ij}C_j^\pi .
\]
We denote its optimal objective value by $\mathrm{OPT}_{\mathrm{MM}}$.
\end{definition}
\begin{definition}[Min-Sum Facility Activation Sequencing]
The \emph{Min-Sum Facility Activation Sequencing} problem, denoted MS-FAS, is
\[
    \min_{\pi} \sum_{i\in\mathcal A} c_i(\pi)
    =
    \min_{\pi} \sum_{i\in\mathcal A}\min_{j\in\mathcal F} d_{ij}C_j^\pi .
\]
We denote its optimal objective value by $\mathrm{OPT}_{\mathrm{MS}}$.
\end{definition}

\begin{figure}[t]
\centering
\includegraphics[width=\linewidth]{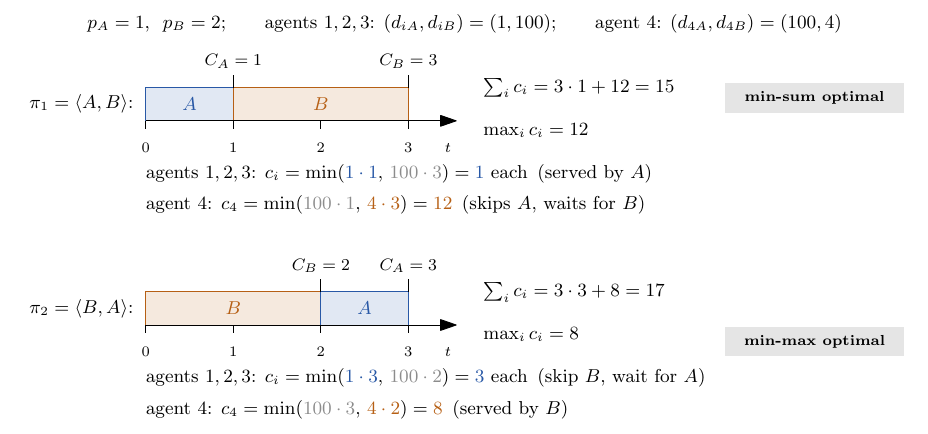}
\caption{A two-facility, four-agent instance on which the two
objectives are optimized by different orderings. Processing times and
waiting penalty rates are shown at the top; each panel shows one schedule of facilities A and B, with time running to the
right. In each cost expression $\min(\cdot,\cdot)$, the colored term is
the connection-delay cost of the facility the agent actually uses, and
the gray term is the rejected alternative. Under
$\pi_1=\langle A,B\rangle$, agent $4$ ignores facility $A$, active from
time $1$, and waits for facility $B$, since $4\cdot 3<100\cdot 1$;
symmetrically, under $\pi_2=\langle B,A\rangle$, agents $1,2,3$ wait
for facility $A$. Since $m=2$, these are the only two orderings, so
$\pi_1$ is the unique min-sum optimum ($15<17$) while $\pi_2$ is the
unique min-max optimum ($8<12$).}
\label{fig:objectives-example}
\end{figure}

\cref{fig:objectives-example} illustrates both objectives on a small instance. The example shows two structural features of the model: an agent may ignore an already active facility and wait for a better match, and the min-sum and min-max objectives may be optimized by different orderings, so the two problems should be treated separately.

Throughout this paper we assume, without loss of generality, that $d_{ij}>0$ for every agent-facility pair.  If an agent $i$ has $d_{ij}=0$ for some facility $j$, then $c_i(\pi)=0$ for every ordering $\pi$, and the agent can be removed from both objectives.  

%% file: 30-min-max.tex
\section{The Fairness Objective}\label{sec_mm}
This section presents our approximation algorithm for the min-max objective (MM-FAS). We introduce a phase-wise weighted pipage rounding scheme that yields an $O(\log n)$-approximation with high probability.

\subsection{A radius-feasibility LP}
Fix a bucket ratio $q>1$. Let $p_{\min}=\min_jp_j$ and define $T_k=q^kp_{\min}$ for $k=0,1,\ldots,K$, where $K$ is the smallest index such that $T_K\ge P$.
We call $[0,T_0]$ bucket $0$ and $(T_{k-1},T_k]$ bucket $k$ for $k=1,\ldots,K$. The rounding step associated with bucket $k$ is called phase $k$.

Given a candidate radius $R$, we ask whether there is a schedule in which every agent can be served within cost $R$. Let $x_{jk}$ represent whether facility $j$ is completed by time $T_k$, and $y_{ijk}$ represent whether agent $i$ is assigned to facility $j$ at bucket $k$. The LP is feasible if
\begin{align}
    \sum_j p_jx_{jk}&\le T_k && \forall k, \label{eq:mm-cap}\\
    \sum_{j,k}y_{ijk}&=1 && \forall i, \label{eq:mm-assign}\\
    \sum_{\ell\le k}y_{ij\ell}&\le x_{jk} && \forall i,j,k, \label{eq:mm-link}\\
    x_{j,k-1}&\le x_{jk} && \forall j,k=1,\ldots,K, \label{eq:mm-mono}\\
    x_{jk}&=0 && \text{if }p_j>T_k, \label{eq:mm-size}\\
    x_{jK}&=1 && \forall j, \label{eq:mm-final}\\
    y_{ijk}&=0 && \forall i,j,k\text{ with }d_{ij}T_k>R, \label{eq:mm-deadline}\\
    0\le x_{jk},y_{ijk}&\le1. \nonumber
\end{align}
The constraint \eqref{eq:mm-cap} is the scheduling capacity constraint.  Constraint \eqref{eq:mm-link} says that agent $i$ can assign to facility $j$ by bucket $k$ only if facility $j$ has already been completed by bucket $k$.  Constraint \eqref{eq:mm-deadline} ensures that the assignment mass of each agent only uses facility--bucket pairs whose cost is at most $R$.  Finally, \eqref{eq:mm-final} together with $T_K\ge P$ ensures that the final bucket schedules every remaining facility.

Let $R_{\LP}$ be the smallest $R$ for which this LP is feasible. Algorithmically, we can find such $R_{\LP}$ by a binary search over $R\in\{d_{ij}T_k:i,j,k\}$.
\begin{lemma}\label{lem:mm-lp-relaxation}
For bucket ratio $q$, $R_{\LP}\le q\mathrm{OPT}_{\mathrm{MM}}$.
\end{lemma}
\begin{proof}
Take an optimal integral ordering, and let $C_j$ be the completion time of facility $j$.  Round $C_j$ up to the first bucket $T_{k(j)}\ge C_j$.  Then $T_{k(j)}\le q C_j$.  Set $x_{jk}=1$ for $k\ge k(j)$ and 0 otherwise.  For each agent $i$, choose a facility $j_i$ minimizing $d_{ij}C_j$ in the optimal ordering, and set $y_{ij_i,k(j_i)}=1$.  Then $ d_{ij_i}T_{k(j_i)}\le q d_{ij_i}C_{j_i}\le q\mathrm{OPT}_{\mathrm{MM}}.$
\end{proof}

\subsection{Rounding Algorithm}
\paragraph{Algorithmic idea.}
In each phase, we round the amplified fractional vector $(z_{\cdot k})$ using weighted pipage rounding proposed by~Gandhi, Khuller, Parthasarathy and Srinivasan~\cite{jacm/GandhiKPS06}. 
The procedure repeatedly pairs two fractional coordinates and moves them in opposite directions so that the processing-weighted sum $\sum_j p_jz_{jk}$ is preserved, which yields a deterministic phase-load bound. The random choice between the two endpoints is chosen so that the move has zero mean, i.e., the current fractional vector is preserved in expectation. This martingale property gives marginal preservation. Every pairwise move makes at least one of the two selected coordinates integral, so the procedure terminates after at most $|U|-1$ pairwise moves, with at most one fractional coordinate remaining. This final coordinate is rounded to one with probability equal to its current value.

We formalize these ideas in \cref{alg:mm-phase-round} and \cref{alg:weighted-pipage}.
\begin{algorithm}[t]
\caption{\textsc{PhaseRound\_MM-FAS}}
\label{alg:mm-phase-round}
\begin{algorithmic}[1]
\Require  LP solution $x$, bucket ratio $q>1$,
amplification parameter $\lambda\ge 1$, and processing times $\{p_j\}_{j\in \mathcal F}$.
\Ensure A facility ordering $\pi$.
\State $\pi\gets$ empty sequence.
\For{$k=0,1,\ldots,K$}
    \State Let $U_k$ be the set of facilities not yet appended to $\pi$.
    \For{each $j\in U_k$}
        \State Set $z_{jk}=\min\{1,\lambda x_{jk}\}$.
    \EndFor
    \State $S_k\gets \textsc{WeightedPipageRound}\left(U_k,\{p_j\}_{j\in U_k},\{z_{jk}\}_{j\in U_k}\right)$.
    \State Append the facilities in $S_k$ to $\pi$ in arbitrary order.
\EndFor
\State \Return $\pi$.
\end{algorithmic}
\end{algorithm}

\begin{algorithm}[t]
\caption{WeightedPipageRound}
\label{alg:weighted-pipage}
\begin{algorithmic}[1]
\Require A set $U$ of facilities, weights $p_j$, and fractional vector $\mathbf z\in[0,1]^U$.
\Ensure A rounded set $S\subseteq U$.
\State Initialize $\boldsymbol{\xi}\gets \mathbf z$.
\While{there are two distinct facilities $a,b\in U$ with $\xi_a,\xi_b\in(0,1)$}
    \State $\Delta^-\gets \min\{\xi_a,(1-\xi_b)p_b/p_a\}$.
    \State $\Delta^+\gets \min\{1-\xi_a,\xi_b p_b/p_a\}$.
    \State With probability $\Delta^+/(\Delta^-+\Delta^+)$:
    \Statex \hspace{2em} set $\xi_a\gets \xi_a-\Delta^-$ and $\xi_b\gets \xi_b+\Delta^-p_a/p_b$.
    \State Otherwise:
    \Statex \hspace{2em} set $\xi_a\gets \xi_a+\Delta^+$ and $\xi_b\gets \xi_b-\Delta^+p_a/p_b$.
\EndWhile
\If{there is one facility $r$ with $\xi_r\in(0,1)$}
    \State Round $\xi_r$ to $1$ with probability $\xi_r$, and to $0$ otherwise.
\EndIf
\State \Return $S=\{j\in U:\xi_j=1\}$.
\end{algorithmic}
\end{algorithm}

\subsection{Analysis}
We use three properties of the weighted pipage-rounding procedure. Related properties were established by Li, Xu, Yang, and Zhang~\cite{ijcai/Li0Y025}. We adapt their analysis to obtain the precise forms needed here and provide self-contained proofs in \cref{app:rouding_properties}. We use these properties in two stages. First, marginal preservation and negative correlation bound the probability that a phase selects no facility capable of serving a fixed agent within the target cost $R_{\mathrm{LP}}$. Applying this bound across phases shows that an agent's bucket-level cost exceeds $R_{\LP}$ with probability at most $e^{-\lambda}$ (\cref{lem:mm-per-agent-failure}). Second, the deterministic load bound converts the bucket-level cost into a bound on the realized cost (\cref{lem:mm-bucket-to-real}). Finally, a union bound over all agents, together with \cref{lem:mm-lp-relaxation}, yields the approximation guarantee in \cref{thm:mm-main}.

\begin{lemma}[\cite{ijcai/Li0Y025}]\label{lem:three-properties}
Fix a phase $k$, let $U_k$ be the set of unscheduled facilities at the start of the phase, and let $S_k$ be the set of facilities selected in phase $k$.  Then:
\begin{enumerate}[leftmargin=*,label=(\ref{lem:three-properties}\ablue{\alph*})]
    \item \textbf{Marginal preservation.} For every $j\in U_k$,
    \(
        \Pr[j\in S_k]=z_{jk}.
    \)
    \item \textbf{Load bound.} The facilities selected in phase k satisfy
    \(
        \sum_{j\in S_k}p_j\le (\lambda+1)T_k
    \)
    with probability 1.
    \item \textbf{Negative correlation.} Define random variable $X_{jk}:=\ind[j\in S_k]$. Then, for every $G\subseteq U_k$,
    \[
        \E\left[\prod_{j\in G}(1-X_{jk})\right]
        \le
        \prod_{j\in G}\big(1-\E[X_{jk}]\big).
    \]
    
\end{enumerate}
\end{lemma}
As an immediate consequence, for every $G\subseteq U_k$,
\begin{equation}\label{eq:one-phase-miss}
\begin{aligned}
    \Pr[S_k\cap G=\emptyset]
    \le \prod_{j\in G}(1-z_{jk})
    \le \exp\left(-\lambda\sum_{j\in G}x_{jk}\right),
\end{aligned}
\end{equation}
where the second inequality uses $z_{jk}=\min\{1,\lambda x_{jk}\}$ and $1-z_{jk}\le e^{-\lambda x_{jk}}$.

Let $H_j$ denote the phase in which facility $j$ is selected by \cref{alg:mm-phase-round}, and define the bucket-level cost of agent $i$ as $ B_i=\min_j d_{ij}T_{H_j}.$
\begin{lemma}[Per-agent failure probability]\label{lem:mm-per-agent-failure}
For every agent $i$,
\[
    \Pr[B_i>R_{\LP}]\le e^{-\lambda}.
\]
\end{lemma}

\begin{proof}
Let \(R=R_{\LP}\). For each phase \(k\), define the good set $ G_{ik}(R)=\{j\in \mathcal F: d_{ij}T_k\le R\}.$ Let \(S_k\) be the set selected in phase \(k\), and define the miss event $ A_k=\{S_k\cap G_{ik}(R)=\emptyset\}.$ By definition, $ B_i>R
   \iff
    \bigcap_{k=0}^K A_k.$
Indeed, \(B_i\le R\) holds exactly when some phase \(k\) selects a facility
\(j\) with \(d_{ij}T_k\le R\), that is, when \(S_k\cap G_{ik}(R)\ne\emptyset\)
for some \(k\).

We first lower bound the amount of LP mass on good pairs: By constraint \eqref{eq:mm-deadline}, we have $y_{ijk}=0$ whenever $d_{ij}T_k>R.$ Thus \(y_{ijk}>0\) only if \(j\in G_{ik}(R)\).  Moreover, constraint \eqref{eq:mm-link} gives $ y_{ijk}\le \sum_{\ell\le k}y_{ij\ell}\le x_{jk}.$ Therefore,
\[
\begin{aligned}
    \sum_{k=0}^K\sum_{j\in G_{ik}(R)}x_{jk}
    &\ge
    \sum_{k=0}^K\sum_{j\in G_{ik}(R)}y_{ijk}  \\
    &=
    \sum_{k=0}^K\sum_{j\in \mathcal F}y_{ijk}
    =
    1,
\end{aligned}
\]
where the second equality uses \(y_{ijk}=0\) outside the good set, and the final equality
follows from constraint \eqref{eq:mm-assign} for agent \(i\).

We now bound the probability of the intersection of the miss events: By chain rule
\[
    \Pr\left[\bigcap_{k=0}^K A_k\right]
    =\prod_{k=0}^K
    \Pr[A_k\mid A_0,\ldots,A_{k-1}].
\]
Observe that the good sets are nested, i.e., $G_{i0}(R)\supseteq G_{i1}(R)\supseteq \cdots \supseteq G_{iK}(R),$ because $T_k$ increases with $k$. So if all previous phases missed their good sets, then every facility in the current good set $G_{ik}(R)$ is still unscheduled, that is $G_{ik}(R)\subseteq U_k$. Therefore we can apply the one-phase miss bound
\eqref{eq:one-phase-miss} with \(G=G_{ik}(R)\), obtaining
\[
    \Pr[A_k\mid A_0,\ldots,A_{k-1}]
    \le
    \exp\left(-\lambda\sum_{j\in G_{ik}(R)}x_{jk}\right).
\]
Multiplying over $k$ gives
\[ 
\begin{aligned} 
\Pr[B_i>R] &=\prod_{k=0}^K\Pr[A_k\mid A_0,\ldots,A_{k-1}]\\
&\le \prod_{k=0}^K \exp\!\left( -\lambda\sum_{j\in G_{ik}(R)}x_{jk} \right)\\ &= \exp\!\left( -\lambda \sum_{k=0}^K\sum_{j\in G_{ik}(R)}x_{jk} \right)\le e^{-\lambda}, \end{aligned}
\]
where the last inequality uses the LP-mass lower bound proved above.
\end{proof}
Since facilities selected within each phase are appended arbitrarily, $B_i$ is only a bucket-level proxy for the realized cost $c_i$; the next lemma bounds the realized cost pessimistically.
\begin{lemma}[Bucket-to-real conversion]
\label{lem:mm-bucket-to-real}
For the ordering $\pi$ returned by \cref{alg:mm-phase-round}, every agent $i$ satisfies
\[
    c_i(\pi)
    \le
    (\lambda+1)\frac{q}{q-1}B_i.
\]
\end{lemma}

\begin{proof}
By \cref{lem:three-properties}, we have $ C_j^\pi
    \le
    \sum_{\ell\leq H_j}(\lambda+1)T_\ell
    \le
    (\lambda+1)\frac{q}{q-1}T_{H_j},$
where the last inequality is the geometric-sum bound.  Thus $ d_{ij}C_j^\pi
    \le
    (\lambda+1)\frac{q}{q-1}d_{ij}T_{H_j}.$
Taking the minimum over facilities gives the claim.
\end{proof}
\subsection{Approximation Guarantee}

\begin{theorem}
\label{thm:mm-main}
For every $q>1$ and $\lambda\ge 1$, \cref{alg:mm-phase-round} returns a schedule $\pi$ satisfying
\[
    \max_{i\in\mathcal A}c_i(\pi)
    \le
    (\lambda+1)\frac{q^2}{q-1}\mathrm{OPT}_{\mathrm{MM}}
\]
with probability at least $1-ne^{-\lambda}$. 
\end{theorem}

\begin{proof}
By \cref{lem:mm-per-agent-failure} and a union bound over all $n$ agents, we have $ \Pr[\exists i:B_i>R_{\LP}]
    \le ne^{-\lambda}.$
Thus, with probability at least $1-ne^{-\lambda}$, every agent satisfies $B_i\le R_{\LP}$. Then \cref{lem:mm-bucket-to-real} gives $ \max_i c_i(\pi)
    \le
    (\lambda+1)\frac{q}{q-1}R_{\LP}.$
By \cref{lem:mm-lp-relaxation}, $R_{\LP}\le q\mathrm{OPT}_{\mathrm{MM}}$.  Combining these inequalities proves the theorem.
\end{proof}

Choosing $q=2$ minimizes $q^2/(q-1)$ and gives the following consequence.

\begin{corollary}
\label{cor:mm-log}
With $q=2$ and $\lambda=\max\{1,\ln n+\ln\ln n\}$, \cref{alg:mm-phase-round} returns, with probability $1-o(1)$, a schedule $\pi$ satisfying $\max_i c_i(\pi)
    \le
    (4+o(1))\ln n\cdot \mathrm{OPT}_{\mathrm{MM}}.$

\end{corollary}
\begin{remark}
Alternatively, taking $\lambda=(c+1)\ln n$ for any constant $c>0$ gives an
$O(\ln n)$-approximation with probability at least
$1-n^{-c}$.
\end{remark}

%% file: 40-min-sum.tex
\section{The Efficiency Objective}\label{sec:ms}
We now turn to the min-sum objective (MS-FAS). Applying the phase-wise weighted pipage-rounding framework of \cref{sec_mm} to a min-sum LP yields a $12.585$-approximation; see \cref{app:1258-approx}. To obtain a better constant, we instead use kernel rounding, a more refined rounding scheme that exploits the global time-indexed structure of the fractional solution rather than relying only on the local, per-phase information retained by phase-wise rounding. Our kernel-rounding algorithm is inspired by the kernel-based LP rounding framework developed for min-sum set cover and its generalizations \cite{BansalBatraFarhadiTetali2021}. The analogy is useful but not exact. At each cost threshold $\tau$, MS-FAS induces pair-specific deadlines
$\tau/d_{ij}$, and facilities have arbitrary processing times. These structural differences prevent a direct invocation of the min-sum set cover analysis. We therefore present a self-contained proof tailored to our model.

\subsection{Overview of our approach}
The expression $\min_j d_{ij} C_j$ is inconvenient to linearize directly. We instead adopt a threshold view. For a connection-delay threshold $\tau$, facility $j$ can serve agent $i$ within this threshold exactly when it is completed by time $\tau/d_{ij}$. This converts the nonlinear minimum into a family of covering constraints over thresholds, and the objective can be represented as the area under each agent's "uncovered" curve.  We therefore begin by formulating a threshold LP relaxation. Its continuous-time indexed form keeps the main ideas transparent, while a polynomial-size geometric discretization is deferred to \cref{app:discretization}. We then apply a kernel transformation to the LP solution, use independent $\alpha$-point rounding to sample tentative times, and order facilities by these
tentative times. Finally, we bound the loss incurred when the tentative
times are converted into actual completion times in the resulting facility order.

We analyze the algorithm in two stages.
Let $B_i$ be the \emph{tentative cost} of agent $i$, namely, the cost before accounting for the additional scheduling delay caused by possible load collisions among facilities. We first show $\mathbb{E}[B_i]\le\frac{\beta}{\beta - 1} L_i,$ where $L_i$ is the LP contribution of agent $i$ (\cref{lem:tentative}). We then convert tentative times into real completion times and prove $\mathbb{E}[c_i]\le(\beta + 1)\mathbb{E}[B_i]$ (\cref{lem:conversion}). Combining the two inequalities, and optimizing over $\beta > 1$ gives the claimed ratio $3 + 2\sqrt{2}$ (\cref{thm:minsum-algo}).

\subsection{The Threshold LP}
The min-sum objective can be written through agent-cost tails:
\[
    c_i(\pi)=\int_0^\infty \mathbf 1[c_i(\pi)>\tau]d\tau.
\]
Thus, instead of modeling $\min_j d_{ij}C_j$ directly, we model the tail event that agent $i$ remains uncovered at each cost threshold $\tau$. 
For each facility $j$, let
$X_j:[0,\infty)\to[0,1]$ be a nondecreasing,
right-continuous function representing the fractional extent
to which facility $j$ is completed by time $t$. We impose the following constraints on $X_j$.
\begin{align}
    X_j(t)&=0 && \forall j,  t<p_j, \label{eq:lp-zero}\\
    X_j(t)&\leq X_j(t') && \forall j, t\leq t'\label{eq:lp-mono}\\
    X_j(t)&=1\quad\text{for sufficiently large }t&& \forall j, \label{eq:lp-one}\\
    \sum_j p_jX_j(t)&\le t && \forall t. \label{eq:lp-capacity}
\end{align}
Constraint \eqref{eq:lp-zero} says that a facility cannot be completed before its own processing time, constraint \eqref{eq:lp-one} says that all facilities must eventually be completed, and constraint \eqref{eq:lp-capacity} says that the total processing time of facilities completed by time $t$ cannot exceed $t$.

For each agent $i$ and cost threshold $\tau$, introduce an uncovered variable $u_i(\tau)$ indicating whether agent $i$ is still uncovered at threshold $\tau$. Agent $i$ is served by threshold $\tau$ if there exists a facility $j$ completed by time $\tau/d_{ij}$, because $ d_{ij}C_j\le \tau
       \iff
        C_j\le \frac{\tau}{d_{ij}}.$
This motivates the threshold-covering constraint
\begin{equation}
    u_i(\tau)+\sum_j X_j\!\left(\frac{\tau}{d_{ij}}\right)\ge1 \qquad\forall i,\tau, \label{eq:lp-cover}
\end{equation}
This constraint \eqref{eq:lp-cover} ensures that $u_i(\tau)$ is $0$ only when some facility $j$ scheduled early enough to serve agent $i$ by threshold $\tau$. In the relaxation, if the total fractional coverage $\sum_jX_j(\tau/d_{ij})$ is less than 1, $u_i(\tau)$  pays for the remaining uncovered amount.

Subsequently, we have the following LP relaxation
\begin{equation}
\begin{aligned}
\min \quad
     \sum_{i\in \mathcal A}\int_0^\infty u_i(\tau)d\tau\quad\text{subject to}\quad
    &X_j(t)=0 && \forall j,\ t<p_j, \\
    &X_j(t)\leq X_j(t') && \forall j, t\leq t'\\
    &X_j(t)=1\quad\text{for sufficiently large }t&& \forall j, \\
    &\sum_j p_jX_j(t)\le t && \forall t, \\
    &u_i(\tau)+\sum_j X_j\!\left(\frac{\tau}{d_{ij}}\right)\ge1 && \forall i,\tau, \\
    &0\le X_j(t), u_i(\tau)\le 1&&\forall i,j,t,\tau.
\end{aligned}
\tag{LP2}
\label{lp:continuous}
\end{equation}
Let $\mathrm{LP}^*$ denote the optimal value of the
threshold LP.
\begin{lemma}\label{lem:lp-relax}
The threshold LP is a relaxation of MS-FAS: $\LP^*\le\mathrm{OPT}_{\mathrm{MS}}$.
\end{lemma}
\begin{proof}
    Take any integral ordering $\pi$ and set $X_j(t)=\1[C_j^\pi\le t]$.  Then \eqref{eq:lp-zero}--\eqref{eq:lp-capacity} hold.  Set $ u_i(\tau)=\1\left[\min_j d_{ij}C_j^\pi>\tau\right].$
If $u_i(\tau)=0$, then some facility $j$ satisfies $C_j^\pi\le \tau/d_{ij}$, so the cover constraint holds.  If $u_i(\tau)=1$, it holds trivially.  Finally, $ \int_0^\infty u_i(\tau)d\tau=\int_0^\infty \1[c_i(\pi)>\tau]d\tau=c_i(\pi).$
Summing over agents and minimizing over $\pi$ proves the claim.
\end{proof}
\subsection{Kernel Rounding}
\paragraph{Motivation.} A natural first attempt is to round the LP solution directly by interpreting $X_j(t)$ as the probability that facility $j$ receives a tentative time at most $t$. This direct rounding, however, does not sufficiently amplify fractional coverage. An agent may be
fractionally covered at a threshold \(\tau\) by many small pieces of LP mass. For
example, the LP may cover agent \(i\) at threshold \(\tau\) using \(r\) facilities,
each contributing roughly \(1/r\) by its corresponding deadline \(\tau/d_{ij}\).
Direct independent rounding would then leave all these facilities unrounded by
their deadlines with probability about $(1-1/r)^r \approx e^{-1}$. Thus, even though the LP regards the agent as fully covered at threshold \(\tau\), the direct rounding can leave a constant probability of failing to obtain any useful
facility. This constant failure probability can create a large tail in the agent's rounded cost.

The kernel transformation is introduced to overcome this obstacle. It spreads and amplifies early fractional mass over later tentative times, with logarithmic accumulation induced by its kernel density $1/s$. Thus the probability of missing all useful facilities decays as the threshold grows, which leads to a constant-factor bound on each agent's expected tentative cost.
\paragraph{Algorithmic ideas.} Fix $\beta > 1$. Given an LP solution $X$, define the transformed cumulative curve
\begin{equation}\label{eq:kernel-transform}
    \widehat Z_j(t)=\beta\int_0^t \frac{X_j(s)}{s}ds,
    \qquad
    Z_j(t)=\min\{1,\widehat Z_j(t)\}.
\end{equation}
The integral is well-defined near zero because $X_j(s)=0$ for $s<p_j$.
Moreover, since $X_j(t)=1$ for sufficiently large $t$, $\widehat Z_j(t)$ diverges as
$t\to\infty$, so $Z_j(t)$ eventually reaches one. 

The algorithm then samples independently $\alpha_j\sim\mathrm{Unif}[0,1]$ and defines the tentative time $ T_j=\inf\{t:Z_j(t)\ge \alpha_j\}.$
Finally, it outputs the order of facilities by increasing $T_j$, with ties broken arbitrarily. We summarize these procedures in \cref{alg:kernel-ms}.

By construction, we have $\Pr[T_j\le t]=Z_j(t)$. The tentative time $T_j$ should be understood as the time at which the rounding wants facility $j$ to become available. The final ordering realizes these priorities sequentially.
\begin{algorithm}[t]
\caption{KernelRound\_MS-FAS}
\label{alg:kernel-ms}
\begin{algorithmic}[1]
\Require LP solution $X$, parameter $\beta>1$.
\For{each facility $j$}
    \State Define $\widehat Z_j(t)=\beta\int_0^t X_j(s)/s\,ds$ and $Z_j(t)=\min\{1,\widehat Z_j(t)\}$.
    \State Sample $\alpha_j\sim U[0,1]$.
    \State Set $T_j=\inf\{t:Z_j(t)\ge \alpha_j\}$.
\EndFor
\State Return facilities in nondecreasing order of $T_j$, breaking ties at random.
\end{algorithmic}
\end{algorithm}

\subsection{Analysis}
We analyze the algorithm in three lemmas.
\paragraph{Kernel load.}
The first lemma says that the tentative schedule has expected processing load at most $\beta t$ before tentative time $t$.

\begin{lemma}[Load bound]\label{lem:load}
For every $t\ge0$,
\[
    \sum_j p_j\Pr[T_j\le t]\le \beta t.
\]
\end{lemma}

\begin{proof}
Since $\Pr[T_j\le t]=Z_j(t)\le \widehat Z_j(t)$,
\[
\begin{aligned}
\sum_j p_j\Pr[T_j\le t]
&\le \sum_jp_j\widehat Z_j(t)\\
&=\beta\int_0^t \frac{\sum_jp_jX_j(s)}{s}ds\\
&\le \beta\int_0^t 1\,ds=\beta t,
\end{aligned}
\]
where the last inequality uses the LP capacity constraint~\eqref{eq:lp-capacity}.
\end{proof}
\paragraph{Tentative cost.}
For agent $i$, define the tentative cost $ B_i=\min_j d_{ij}T_j.$
This is the cost agent $i$ would pay if tentative times were real completion times. And let $L_i$ denote agent $i$'s LP cost, i.e., $L_i:=\int_0^\infty u_i(\tau)\,d\tau$.

\begin{lemma}[Tentative cost bound]\label{lem:tentative}
For every agent $i$,
\[
    \E[B_i]\le \frac{\beta}{\beta-1}L_i.
\]
\end{lemma}
\begin{proof}
Fix an agent $i$ and a threshold $\tau$.  The event $B_i>\tau$ means $T_j>\tau/d_{ij}$ for every facility $j$.  By independence of $T_j$'s,
\begin{align*}
    \Pr[B_i>\tau]
    &=\prod_j\left(1-Z_j(\tau/d_{ij})\right) \\
    &\le \exp\left(-\sum_j\widehat Z_j(\tau/d_{ij})\right).
\end{align*}
where we used $1-\min\{1,x\}\leq e^{-x}$.
Since $B_i$ depends only on $X$, we may without loss of
generality choose the uncovered variables pointwise
minimally; doing so only strengthens the claimed bound.
Thus, $u_i(\tau)
=
\max\left\{
0,\,
1-\sum_jX_j(\tau/d_{ij})
\right\},$
and define the fractional-satisfaction curve
\begin{equation}\label{eq:g-def}
g_i(\tau)
=
1-u_i(\tau)
=
\min\left\{
1,\,
\sum_jX_j(\tau/d_{ij})
\right\}.
\end{equation}
Moreover, $g_i$ vanishes in a neighborhood of zero, so the integrals below are well defined. Using the kernel definition and substituting
$v=d_{ij}s$, we obtain
\begin{align*}
\sum_j\widehat Z_j(\tau/d_{ij})
&=
\beta\sum_j
\int_0^{\tau/d_{ij}}
\frac{X_j(s)}{s}\,ds\\
&=
\beta\int_0^\tau
\frac{\sum_jX_j(v/d_{ij})}{v}\,dv\\
&\ge
\beta\int_0^\tau
\frac{g_i(v)}{v}\,dv,
\end{align*}
where the last inequality follows from
\eqref{eq:g-def}. Hence,
\begin{equation}\label{eq:tail-bi}
\Pr[B_i>\tau]
\le
\exp\left(
-\beta\int_0^\tau\frac{g_i(v)}{v}\,dv
\right).
\end{equation}

By definition, each $X_j$ is nondecreasing and
right-continuous. Consequently, $g_i$ is nondecreasing and
right-continuous, takes values in $[0,1]$, and tends to $1$
as $\tau\to\infty$. Thus $g_i$ is the distribution function
of an auxiliary nonnegative random variable $S_i$, i.e., $\Pr[S_i\le s]=g_i(s)\text{ for every }s\ge0.$  The preceding vanishing property also implies that $S_i$ is
bounded away from zero almost surely. Let $\log^+x:=\max\{0,\log x\}.$ For every $\tau>0$, Tonelli's theorem gives
\begin{align*}
\int_0^\tau\frac{g_i(v)}{v}\,dv
&=
\int_0^\tau
\frac{\Pr[S_i\le v]}{v}\,dv\\
&=
\E\left[
\int_0^\tau
\frac{\mathbf 1[S_i\le v]}{v}\,dv
\right]\\
&=
\E\left[
\log^+\left(\frac{\tau}{S_i}\right)
\right].
\end{align*}
Since $x\mapsto e^{-x}$ is convex, Jensen's inequality and
\eqref{eq:tail-bi} imply
\begin{align*}
\Pr[B_i>\tau]
&\le
\exp\left(
-\beta
\E\left[
\log^+\left(\frac{\tau}{S_i}\right)
\right]
\right)\\
&\le
\E\left[
\exp\left(
-\beta\log^+\left(\frac{\tau}{S_i}\right)
\right)
\right]\\
&=
\E\left[
\min\left\{
1,\left(\frac{S_i}{\tau}\right)^\beta
\right\}
\right].
\end{align*}

Using the tail-integral identity and Tonelli's theorem again,
\begin{align*}
\E[B_i]
&=
\int_0^\infty\Pr[B_i>\tau]\,d\tau\\
&\le
\E\left[
\int_0^\infty
\min\left\{
1,\left(\frac{S_i}{\tau}\right)^\beta
\right\}
\,d\tau
\right].
\end{align*}
For every fixed $s>0$,
\begin{align*}
\int_0^\infty
\min\left\{
1,\left(\frac{s}{\tau}\right)^\beta
\right\}
\,d\tau
&=
\int_0^s1\,d\tau
+
\int_s^\infty
\left(\frac{s}{\tau}\right)^\beta
\,d\tau\\
&=
s+\frac{s}{\beta-1}\\
&=
\frac{\beta}{\beta-1}s,
\end{align*}
where the integral converges because $\beta>1$. Therefore,
\[
\E[B_i]
\le
\frac{\beta}{\beta-1}\E[S_i].
\]
Finally, since $g_i$ is the distribution function of $S_i$,
\[
\E[S_i]
=
\int_0^\infty\Pr[S_i>\tau]\,d\tau
=
\int_0^\infty(1-g_i(\tau))\,d\tau
=
\int_0^\infty u_i(\tau)\,d\tau
=
L_i.
\]
Hence,
\[
\E[B_i]
\le
\frac{\beta}{\beta-1}L_i.
\]
\end{proof}
The main point of the lemma is that the kernel turns LP coverage
appearing at threshold \(s\) into a polynomial miss-probability tail
\((s/\tau)^\beta\) at later thresholds \(\tau\ge s\).  Integrating this tail
is exactly where the factor \(\beta/(\beta-1)\) comes from.
\paragraph{Tentative-to-real conversion.}
The algorithm outputs an ordering $\pi$ by sorting facilities by
their tentative times $T_j$. Recall that $C_j^\pi$ denotes the completion
time of facility $j$ under $\pi$, and
$c_i(\pi)=\min_{j\in\mathcal F}d_{ij}C_j^\pi$ denotes agent $i$'s
realized cost.

The tentative cost \(B_i\) is not itself the realized cost, since sorting by tentative
times can create load collisions, many facilities may receive tentative
times at most \(s\), and all of their processing can delay a facility with
tentative time \(s\). \cref{lem:load} controls this collision load, allowing us to bound the conversion loss.
\begin{lemma}[Conversion bound]\label{lem:conversion}
For every agent $i$,
\[
    \E[c_i(\pi)]\le (\beta+1)\E[B_i].
\]
\end{lemma}
\begin{proof}
Let $j^*=\argmin_j d_{ij}T_j$, breaking ties arbitrarily.  Then $B_i=d_{ij^*}T_{j^*}$.  Condition on the event $j^*=j$ and $T_j=s$\footnote{Conditional distributions in this proof are understood as regular conditional distributions and the statements hold for almost every $s$}.  Under this conditioning, $B_i=d_{ij}s$, and the real cost of agent $i$ is at most $d_{ij}C_j^{\pi}$. Since the schedule orders facilities by tentative time,
\[
    C_j^{\pi}\le p_j+\sum_{\ell\ne j:\,T_\ell\le s}p_\ell.
\]
Because $Z_j(t)=0$ for $t<p_j$, the sampled tentative time satisfies $T_j\ge p_j$, and so $p_j\le s$.

Given $T_j=s$, the event $j^*=j$ is equivalent to
\[
    d_{ij}s\le d_{i\ell}T_\ell~\forall\ell\neq j,\quad\text{or say }T_\ell\geq \frac{d_{ij}}{d_{i\ell}}s \eqqcolon a_\ell(s)
~\forall\ell\neq j.\]
Now fix $h\neq j$, conditioning on $j$ being the winner imposes a lower bound on $T_h$. We show that this conditioning cannot increase the probability that $T_h\le s$. Recall $Z_h(t)=\Pr[T_h\le t]$.

If $a_h(s)\leq s$, then
\[
    \Pr[T_h\le s\mid T_h\ge a_h(s)]=\frac{Z_h(s)-Z_h(a_h(s))}{1-Z_h(a_h(s))}
    \le Z_h(s),
\]
This equality is valid because $\Pr[T_h=t]=0$ for any fixed $t$.

If $a_h(s)>s$, the conditional probability is zero.  

Thus
\begin{align*}
    \Pr[T_h\le s\mid j^*=j,T_j=s]&= \Pr[T_h\leq s\mid T_j=s, ~T_{\ell}\geq a_{\ell}(s)~\forall \ell\neq j]\\
    &=\Pr[T_h\leq s\mid T_h\geq a_h(s)]\\
    &\leq Z_h(s).
\end{align*}
The last equality follows from independence of $T_\ell$'s.

Therefore,
\begin{align*}
    \E[ C_j^{\pi}\mid j^*=j,T_j=s]&\leq s+\sum_{h\ne j}
    p_h\Pr[T_h\le s\mid j^*=j,T_j=s]\\
    &\le s+\sum_h p_h\Pr[T_h\le s] \\
    &\le s+\beta s
    =(\beta+1)s,
\end{align*}
where the second inequality follows from \cref{lem:load}.  Multiplying by $d_{ij}$ and then taking expectation over $j^*$ and $T_{j^*}$ gives the claim.
\end{proof}

\subsection{Approximation Guarantee}
\begin{theorem}\label{thm:minsum-algo}
For every $\beta>1$, applying \cref{alg:kernel-ms} to the optimal LP solution
returns a random ordering $\pi$ satisfying
\[
\E\left[\sum_i c_i(\pi)\right]
\le
\frac{\beta(\beta+1)}{\beta-1}
\mathrm{OPT}_{\mathrm{MS}}.
\]
Optimizing over $\beta>1$ gives a
$(3+2\sqrt2)$-approximation in expectation.
\end{theorem}
\begin{proof}
Let $(X^*,u^*)$ be an optimal solution, whose existence we establish in \cref{app:infimum_attainable}.
Applying \cref{lem:tentative,lem:conversion} to
$(X^*,u^*)$ gives
\[
\E[c_i(\pi)]
\le
(\beta+1)\E[B_i]
\le
\frac{\beta(\beta+1)}{\beta-1}L_i^*
\]
Summing over all agents and applying \cref{lem:lp-relax} proves the
stated bound. Finally, $\beta(\beta+1)/(\beta-1)$ is minimized over
$\beta>1$ at $\beta=1+\sqrt2$, where it equals $3+2\sqrt2$.
\end{proof}

\cref{app:discretization} gives a geometric-grid discretization.  It loses a factor $1+o(1)$, yielding the following result.

\begin{corollary}\label{cor:minsum-discrete}
For every fixed $\eta>0$, MS-FAS admits a polynomial-time randomized $(3+2\sqrt2+\eta)$-approximation in expectation.
\end{corollary}
\begin{remark}
    The kernel scheme could also be adapted to obtain a logarithmic guarantee for the min-max objective, but it is less convenient for that setting. The reason is structural: A kernel-based analysis would require simultaneous control over both the tentative cost $B_i$ and the additional random delay incurred when tentative times are converted into a real sequence. In contrast, the phase-wise scheme builds load control directly into the rounding procedure. Consequently, the tentative-to-real conversion becomes deterministic, and the analysis reduces to bounding the tail probability of the proxy cost $B_i$ only.
\end{remark}

%% file: 50-hardness.tex
\section{Hardness Results}\label{sec_hardness}
Both objectives inherit their hardness from classical covering problems. The min-max version contains Set Cover as a special case, while the min-sum version contains Min-Sum Set Cover (MSSC) as a special case.
\subsection{Min-Max Hardness}
\begin{lemma}\label{lem:mm-hard}
 MM-FAS is a generalization of Set Cover.
\end{lemma}
\begin{proof}
An instance of Set Cover consists of a universe $U=\{e_1,\ldots,e_n\}$ and a family of sets $S_1,\ldots,S_m\subseteq U$, and asks for a minimum-cardinality subfamily whose union is $U$. Given such an instance, construct an MM-FAS instance with one agent $i$ for each element $e_i$ and one facility $j$ for each set $S_j$. Set $p_j=1$ for every $j$. Choose $M>m$ and define
\[
d_{ij}=\begin{cases}
1, & e_i\in S_j,\\
M, & e_i\notin S_j.
\end{cases}
\]
For any ordering, completion times are positions $1,2,\ldots,m$. A set not containing $e_i$ has cost at least $M>m$ for agent $i$, whereas a set containing $e_i$ has cost at most $m$. Hence agent $i$ chooses the first set in the ordering that contains $e_i$, and its cost equals the first-cover position of $e_i$. Consequently, $\max_i c_i(\pi)$ is the first prefix length by which all elements of $U$ have been covered. Minimizing this value over orderings is precisely the minimum cardinality of a set cover.
\end{proof}
Therefore, the logarithmic inapproximability of Set Cover transfers to MM-FAS~\cite{Feige1998SetCover,Moshkovitz2015SetCover}.
\begin{theorem}
    \textsc{MM-FAS} is $\Omega(\log n)$-hard to approximate under the standard logarithmic hardness for Set Cover.
    \label{thm:hardness-minmax}
\end{theorem}

\subsection{Min-Sum Hardness}
\begin{lemma}\label{lemma:minsum-hard}
    MS-FAS is a generalization of the MSSC.
\end{lemma}
\begin{proof}
An instance of MSSC has the same set-system input $U,S_1,\ldots,S_m$, but a solution is an ordering of the sets and the cost of element $e_i$ is the position of the first set containing it. Use the same construction as in \cref{lem:mm-hard}. As shown there, under any ordering, agent $i$ chooses the first set containing $e_i$, and its cost equals the first-cover position of $e_i$. Therefore, $\sum_i c_i(\pi)$ is exactly the MSSC objective.
\end{proof}
Therefore, the factor-$4$ inapproximability barrier for Min-Sum Set Cover transfers to MS-FAS \cite{FeigeLovaszTetali2004MSSC}.
\begin{theorem}\label{thm:hardness-minsum}
For every fixed $\varepsilon>0$, MS-FAS admits no polynomial-time $(4-\varepsilon)$-approximation unless $\PP=\NP$.
\end{theorem}

%% file: 60-conclusion.tex
\section{Conclusion and Further Work}\label{sec_conclusion}
 We introduced Facility Activation Sequencing as a model for the staged
deployment of facilities or services under heterogeneous waiting-penalty rates.
The problem lies at the interface of scheduling and facility location: facilities
must be activated over time, while agents evaluate them according to both
suitability and activation time. The min-sum version captures an efficiency
criterion, whereas the min-max version captures a fairness criterion.

Both objectives inherit hardness from classical ordering and covering problems,
but they also admit nontrivial approximation guarantees. For the min-max version, we gave a $((4+o(1))\ln n)$-approximation with high probability via phase-wise weighted pipage rounding. For the min-sum version, we gave, for every fixed $\eta>0$, a randomized polynomial-time $(3+2\sqrt{2}+\eta)$-approximation via kernel rounding.

Several questions remain open. The most immediate is to close the approximation gap for the min-sum objective. The current algorithm gives factor $3+2\sqrt 2+\eta$, while the inherited hardness barrier is $4-\varepsilon$. It would be interesting to know whether the kernel analysis can be strengthened, whether a different approach gives a better constant, or whether a hardness result above 4 can be proved for the facility activation setting.

Another direction is to study additional structure in the waiting-penalty rates. Our hardness results do not require the values $d_{ij}$ to form a metric. In applications where these values arise from a metric or from a geometric embedding, stronger guarantees may be possible. Our  algorithms apply unchanged to such restricted instances, but the present  hardness reductions do not necessarily preserve metric or geometric  structure.

One can also enrich the scheduling side of the model. Incorporating opening  costs, facility capacities, release dates, precedence constraints, or multiple construction crews would make the model closer to many deployment  settings and connect it more directly to scheduling with resource constraints. These extensions may require new relaxations, since the current  algorithms rely heavily on the fact that a solution is a single nonpreemptive activation sequence.

Finally, the min-sum and min-max objectives studied in this paper can be viewed as the $\ell_1$- and $\ell_\infty$-norms of the agent-cost vector, respectively. Intermediate objectives, such as $\ell_p$ norms, ordered norms, or budgeted fairness constraints, may provide a more flexible way to interpolate between aggregate efficiency and worst-case fairness.

\paragraph{AI Disclosure.} We did the research for the conference version before GPT-5.5 came out (at a time when we did not see much use for AI in theoretical research), without using generative AI for the research itself. We did use Grammarly to polish the writing. For this full version, we used GPT-6 Astra to double-check our proofs and claims. It suggested some additional technical details to make the proofs more rigorous, but we decided to keep most of our original presentation to stay close to the conference version. We did, however, use it to simplify the proof of Lemma 4.3, and present the simplified proof here. The authors take full responsibility for the content of this work.

%% file: 70-appendix.tex
\section{Other Measurements}
\label{sec:othermeasure}

In our setting, the waiting penalty rate $d_{ij}$ essentially encodes the agent's preference over facilities, and our core task is to balance the agent's preference over facilities and the waiting time $C_j$. The product $d_{ij}C_j$ is not the only possible way to represent this tradeoff. One could instead introduce a one-time connection or mismatch cost $a_{ij}$ and define the cost of assigning agent $i$ to facility $j$ as $ a_{ij}+C_j$ or, more generally, as $ \alpha a_{ij}+\gamma C_j^\pi$.

Such an additive formulation is natural when facility
mismatch and waiting are regarded as separate burdens.
Because the two terms may have different units and numerical
scales, however, their relative weight $\alpha/\gamma$ must
be calibrated. The induced trade-off can also change under a
change of units unless these coefficients are adjusted.
Moreover, the marginal cost of waiting in the additive model
is always $\gamma$, independent of the facility--agent
match.

Our multiplicative formulation captures a different
behavior: the facility--agent match determines the cost of
waiting itself. Delaying facility $j$ by one additional unit
increases the cost of agent $i$ by $d_{ij}$. Hence a
preferred facility, with a smaller value of $d_{ij}$, is
naturally worth waiting longer for, whereas a less suitable
facility is attractive only if it becomes available
sufficiently early. Equivalently, for a fixed
connection-delay budget $\tau$, facility $j$ remains
acceptable to agent $i$ as long as
$C_j\le\tau/d_{ij}$.

The multiplicative model is not universally preferable. An
additive formulation may be more appropriate when mismatch
incurs a fixed one-time cost and waiting has a universal
per-unit cost. The multiplicative formulation is natural for
the regime considered here, in which preference is expressed
through facility-dependent willingness to wait.

\section{Proof of \cref{lem:three-properties}}\label{app:rouding_properties}
Fix a phase \(k\), and suppress the phase index whenever it is clear. Recall that $z_j=\min\{1,\lambda x_j\}.$ The rounding subroutine starts from the fractional vector $\boldsymbol{\xi}^{(0)}=\mathbf z$ and repeatedly performs weighted pipage moves.  At the end, it returns the set $S=\{j\in U:\xi_j=1\}.$ And $ X_j=\mathbf 1[j\in S]$ is the final rounded indicator.

\subsection{Marginal preservation}
We show that each coordinate of the working vector $\boldsymbol{\xi}$ is a martingale during
the pipage process. Consider one pipage move on fractional coordinates \(a,b\).  For coordinate
\(a\), the expected change is
\[
    \frac{\Delta^+}{\Delta^-+\Delta^+}(-\Delta^-)
    +
    \frac{\Delta^-}{\Delta^-+\Delta^+}(\Delta^+)
    =0.
\]
Hence
\[
    \mathbb E[\xi_a^{\mathrm{next}}\mid \boldsymbol{\xi}]
    =
    \xi_a.
\]
Similarly, for coordinate \(b\), the expected change is
\[
    \frac{\Delta^+}{\Delta^-+\Delta^+}
    \left(\Delta^-\frac{p_a}{p_b}\right)
    -
    \frac{\Delta^-}{\Delta^-+\Delta^+}
    \left(\Delta^+\frac{p_a}{p_b}\right)
    =0,
\]
so
\[
    \mathbb E[\xi_b^{\mathrm{next}}\mid \boldsymbol{\xi}]
    =
    \xi_b.
\]
All other coordinates are unchanged.  Therefore, for every coordinate \(j\),
\[
    \mathbb E[\xi_j^{(r+1)}\mid \boldsymbol{\xi}^{(r)}]
    =
    \xi_j^{(r)}.
\]
By iterating conditional expectation,
\[
    \mathbb E[\xi_j^{\mathrm{term}}]=\xi_j^{(0)}=z_j,
\]
where \(\boldsymbol{\xi}^{\mathrm{term}}\) denotes the vector after the pairwise
pipage moves terminate.

At that point, at most one coordinate remains fractional.  If no coordinate
is fractional, then \(X_j=\xi_j^{\mathrm{term}}\) and the claim follows.
If one coordinate \(r\) remains fractional, say
\[
    \xi_r^{\mathrm{term}}=\theta\in(0,1),
\]
the algorithm rounds it to \(1\) with probability \(\theta\), and to \(0\)
otherwise.  Thus
\[
    \mathbb E[X_r\mid \boldsymbol{\xi}^{\mathrm{term}}]=\theta
    =
    \xi_r^{\mathrm{term}},
\]
and all other coordinates are unchanged.  Hence
\[
    \mathbb E[X_j\mid \boldsymbol{\xi}^{\mathrm{term}}]
    =
    \xi_j^{\mathrm{term}}
    \qquad \forall j.
\]
Taking expectation again gives
\[
    \mathbb E[X_j]
    =
    \mathbb E[\xi_j^{\mathrm{term}}]
    =
    z_j.
\]

\subsection{Load bound}
First observe that
\[
    \sum_{j\in U}p_jz_j
    =
    \sum_{j\in U}p_j\min\{1,\lambda x_j\}
    \le
    \lambda\sum_{j\in U}p_jx_j
    \le
    \lambda\sum_jp_jx_{j}
    \le
    \lambda T.
\]
The last inequality is the constraint \eqref{eq:mm-cap} for bucket \(k\).

Every pairwise pipage move preserves the weighted sum $\sum_{j\in U}p_j\xi_j.$ Indeed, the update changes \(p_a\xi_a\) and \(p_b\xi_b\) by equal and
opposite amounts.  Therefore, after all pairwise moves terminate,
\[
    \sum_{j\in U}p_j\xi_j^{\mathrm{term}}=\sum_{j\in U}p_jz_j
    \le
    \lambda T.
\]

If the terminal vector is integral, then
\[
    \sum_{j\in S}p_j
    =
    \sum_{j\in U}p_j\xi_j^{\mathrm{term}}
    \le
    \lambda T
    \le
    (\lambda+1)T.
\]
Otherwise, there is exactly one fractional coordinate \(r\).  If it is rounded
down, the load only decreases.  If it is rounded up, the load increases by at
most
\[
    (1-\xi_r^{\mathrm{term}})p_r\le p_r.
\]
Since \(\xi_r^{\mathrm{term}}>0\), the initial value \(z_r\) must have been
positive.  Hence \(x_{rk}>0\).  By the LP constraint \eqref{eq:mm-size}, we have $p_r\le T_k=T.$ Thus even in the round-up case,
\[
    \sum_{j\in S}p_j
    \le
    \lambda T+T
    =
    (\lambda+1)T.
\]

\subsection{Negative correlation}
It remains to prove that for every \(G\subseteq U_k\),
\[
    \E\left[\prod_{j\in G}(1-X_j)\right]
    \le
    \prod_{j\in G}(1-z_j).
\]
Fix such a set \(G\). Define
\[
    \Phi_G(\boldsymbol{\xi})
    =
    \prod_{j\in G}(1-\xi_j).
\]
We show that \(\Phi_G(\boldsymbol{\xi})\) is a supermartingale throughout the
pairwise pipage process.

Consider one pipage move on coordinates \(a,b\). Parameterize the move by
\[
    \xi_a(\theta)=\xi_a+\theta,
    \qquad
    \xi_b(\theta)=\xi_b-\theta\frac{p_a}{p_b}.
\]
The two endpoints correspond to \(\theta=-\Delta^-\) and
\(\theta=\Delta^+\), and the endpoint probabilities are chosen so that
\[
    \E[\theta]
    =
    \frac{\Delta^+}{\Delta^-+\Delta^+}(-\Delta^-)
    +
    \frac{\Delta^-}{\Delta^-+\Delta^+}(\Delta^+)
    =
    0.
\]

There are three cases. If neither \(a\) nor \(b\) lies in \(G\), then
\(\Phi_G\) does not change. If exactly one of \(a,b\) lies in \(G\), then
\(\Phi_G(\boldsymbol{\xi}(\theta))\) is linear in \(\theta\). Since
\(\E[\theta]=0\),
\[
    \E[\Phi_G(\boldsymbol{\xi}^{\mathrm{next}})\mid \boldsymbol{\xi}]
    =
    \Phi_G(\boldsymbol{\xi}).
\]

It remains to consider the case \(a,b\in G\). Let
\[
    C=\prod_{j\in G\setminus\{a,b\}}(1-\xi_j)\ge0.
\]
Along the pipage line,
\[
\begin{aligned}
    \Phi_G(\boldsymbol{\xi}(\theta))
    &=
    C(1-\xi_a-\theta)
    \left(1-\xi_b+\theta\frac{p_a}{p_b}\right).
\end{aligned}
\]
This is a quadratic function of \(\theta\) whose coefficient of
\(\theta^2\) is
\[
    -C\frac{p_a}{p_b}\le0.
\]
Hence \(\Phi_G(\boldsymbol{\xi}(\theta))\) is concave in \(\theta\). By Jensen's
inequality and \(\E[\theta]=0\),
\[
    \E[\Phi_G(\boldsymbol{\xi}^{\mathrm{next}})\mid \boldsymbol{\xi}]
    \le
    \Phi_G(\boldsymbol{\xi}).
\]
Thus \(\Phi_G(\boldsymbol{\xi})\) is a supermartingale during the pairwise
pipage moves. Taking expectations and iterating over all pipage moves gives
\[
\E\left[\Phi_G(\boldsymbol{\xi}^{\mathrm{term}})\right]\leq \E\left[\Phi_G(\boldsymbol{\xi}^{(0)})\right]=\Phi_G(\mathbf z)=\prod_{j\in G}(1-z_j)
\]

After the pairwise moves terminate, at most one fractional coordinate remains.
If no fractional coordinate remains, we are done. If one fractional coordinate \(r\) remains, say
\(\xi_r^{\mathrm{term}}=\rho\), then it is rounded to \(1\) with probability
\(\rho\) and to \(0\) otherwise.  If \(r\notin G\), \(\Phi_G\) is unchanged.
If \(r\in G\), then
\[
    \mathbb E[1-X_r\mid \boldsymbol{\xi}^{\mathrm{term}}]
    =
    1-\rho
    =
    1-\xi_r^{\mathrm{term}}.
\]
All other factors are fixed.  Therefore
\[
    \mathbb E\left[
        \prod_{j\in G}(1-X_j)
        \,\middle|\,
        \boldsymbol{\xi}^{\mathrm{term}}
    \right]
    =
    \Phi_G(\boldsymbol{\xi}^{\mathrm{term}}).
\]
Taking expectation yields
\[
    \mathbb E\left[\prod_{j\in G}(1-X_j)\right]
    =
    \mathbb E[\Phi_G(\boldsymbol{\xi}^{\mathrm{term}})]
    \le
    \prod_{j\in G}(1-z_j).
\]
Using marginal preservation, \(\E[X_j]=z_j\), this can be written as
\[
    \E\left[\prod_{j\in G}(1-X_j)\right]
    \le
    \prod_{j\in G}\bigl(1-\E[X_j]\bigr).
\]
This proves negative correlation

\section{A 12.585-approximation for Min-Sum Objective}\label{app:1258-approx}
This appendix records an alternative analysis of the phase-wise weighted pipage rounding scheme for MS-FAS. Although the resulting approximation factor is weaker than the kernel-based guarantee in the main text, the argument shows that the same rounding framework used for MM-FAS already gives a constant-factor approximation for the min-sum objective. The main difference is in the analysis: rather than bounding the probability that an agent misses one target radius, we bound the entire tail of its bucket-level cost and integrate this tail to control its expectation.

\subsection{LP relaxation and rounding}

Fix a bucket ratio $q>1$, and use the same geometric bucket times $T_k=q^k p_{\min}$, for $k=0,\ldots,K$, as in the min-max relaxation. We retain constraints~\eqref{eq:mm-cap}--\eqref{eq:mm-final} of that relaxation and omit only the constraint~\eqref{eq:mm-deadline}. The objective is now
\[
    \min \sum_{i\in A}\sum_{j\in F}\sum_{k=0}^K d_{ij}T_k y_{ijk}.
\]
For an agent $i$, write
\[
    L_i
    :=\sum_{j\in F}\sum_{k=0}^K d_{ij}T_k y_{ijk},
    \qquad
    \mathrm{LP}:=\sum_{i\in A}L_i.
\]

\begin{lemma}
Using the same argument in $\cref{lem:mm-lp-relaxation}$, we can show
\label{lem:ms-phase-lp}
$ \mathrm{LP}\le q\,\mathrm{OPT}_{\mathrm{MS}}.$
\end{lemma}
Similarly, run \cref{alg:mm-phase-round} and \cref{alg:weighted-pipage} on the LP solutions. So the marginal, load, and negative-correlation properties from \cref{lem:three-properties} continue to hold.
\subsection{Expected bucket-level cost}

For MM-FAS, it is enough to control the single failure probability $\Pr[B_i>R_{\mathrm{LP}}]$. For MS-FAS, we instead bound $\Pr[B_i>\tau]$ for every threshold $\tau$ and then use the tail identity $\mathbb{E}[B_i]=\int_0^\infty \Pr[B_i>\tau]d\tau$.

\begin{lemma}
\label{lem:ms-phase-bucket-cost}
For every agent $i$, if $1<q<e^\lambda$, then
\[
    \mathbb{E}[B_i]
    \le
    \frac{1-e^{-\lambda}}{1-qe^{-\lambda}}\,L_i.
\]
\end{lemma}

\begin{proof}
Fix an agent $i$ and a threshold $\tau\ge0$. For each phase $k$, define the set of facilities that would give $i$ bucket-level cost at most $\tau$ by
\[
    G_{ik}(\tau):=\{j\in F:d_{ij}T_k\le\tau\}.
\]
By the same conditional phase-by-phase calculation as in the proof of \cref{lem:mm-per-agent-failure}, we have
\begin{equation}
\label{eq:ms-phase-tail-first}
    \Pr[B_i>\tau]
    \le
    \exp\!\left(
        -\lambda\sum_{k=0}^K\sum_{j\in G_{ik}(\tau)}x_{jk}
    \right).
\end{equation}
For $j\in F$ and $\ell\in\{0,\ldots,K\}$, let
\[
    N^K_{ij\ell}(\tau)
    :=\bigl|\{k:\ell\le k\le K,\ d_{ij}T_k\le\tau\}\bigr|.
\]
Using the LP constraint $\sum_{r\le k}y_{ijr}\le x_{jk}$ and changing the order of summation, we obtain
\begin{align*}
\sum_{k=0}^K\sum_{j\in G_{ik}(\tau)}x_{jk}
&\ge
\sum_{k=0}^K\sum_{j:d_{ij}T_k\le\tau}\sum_{\ell\le k}y_{ij\ell} \\
&=
\sum_{j\in F}\sum_{\ell=0}^K y_{ij\ell}N^K_{ij\ell}(\tau).
\label{eq:ms-phase-useful-mass}
\end{align*}
Since $\sum_{j,\ell}y_{ij\ell}=1$ and $s\mapsto e^{-\lambda s}$ is convex, Jensen's inequality imply
\begin{equation}
\label{eq:ms-phase-tail-mixture}
    \Pr[B_i>\tau]
    \le
    \sum_{j\in F}\sum_{\ell=0}^K
    y_{ij\ell}e^{-\lambda N^K_{ij\ell}(\tau)}.
\end{equation}

Let $\overline B_i:=\min_j d_{ij}T_K$. As observed above, all facilities are selected by phase $K$, and hence $B_i\le\overline B_i$ deterministically. For a fixed pair $(j,\ell)$, extend the count to all later bucket indices by
\[
    N_{ij\ell}(\tau)
    :=\bigl|\{k\ge\ell:d_{ij}T_k\le\tau\}\bigr|.
\]
Because $\overline B_i\le d_{ij}T_K$, we have $N^K_{ij\ell}(\tau)=N_{ij\ell}(\tau)$ for every $0\le\tau\le\overline B_i$. Therefore, integrating \cref{eq:ms-phase-tail-mixture} gives
\begin{equation}
\label{eq:ms-phase-tail-integral}
\begin{aligned}
    \mathbb{E}[B_i]
    &=\int_0^{\overline B_i}\Pr[B_i>\tau]d\tau \\
    &\le
    \sum_{j,\ell}y_{ij\ell}
    \int_0^\infty e^{-\lambda N_{ij\ell}(\tau)}d\tau.
\end{aligned}
\end{equation}

It remains to evaluate the last integral. Fix $(j,\ell)$ and put $b=d_{ij}T_\ell$. The count is zero on $[0,b)$, and for every integer $r\ge0$ it equals $r+1$ on $[q^rb,q^{r+1}b)$. Consequently, when $qe^{-\lambda}<1$,
\begin{align*}
\int_0^\infty e^{-\lambda N_{ij\ell}(\tau)}d\tau
&=b+\sum_{r=0}^\infty(q^{r+1}b-q^rb)e^{-\lambda(r+1)}\\
&=b\left(1+\frac{(q-1)e^{-\lambda}}{1-qe^{-\lambda}}\right)\\
&=b\,\frac{1-e^{-\lambda}}{1-qe^{-\lambda}}.
\end{align*}
Substituting this expression into \cref{eq:ms-phase-tail-integral} yields
\[
    \mathbb{E}[B_i]
    \le
    \frac{1-e^{-\lambda}}{1-qe^{-\lambda}}
    \sum_{j,\ell}d_{ij}T_\ell y_{ij\ell}
    =
    \frac{1-e^{-\lambda}}{1-qe^{-\lambda}}L_i.
\]
\end{proof}
\subsection{Approximation guarantee}

Because the rounding rule and the deterministic phase-load bound are exactly the same as for MM-FAS, \cref{lem:mm-bucket-to-real} applies verbatim. Thus every outcome of the algorithm satisfies
\begin{equation}
\label{eq:ms-phase-conversion}
    c_i(\pi)
    \le
    (\lambda+1)\frac{q}{q-1}B_i
    \qquad\text{for every agent }i.
\end{equation}

\begin{theorem}
\label{thm:ms-phase-approx}
For every $q>1$ and $\lambda\ge1$ satisfying $q<e^\lambda$, the phase-wise weighted pipage rounding algorithm returns a schedule $\pi$ such that
\[
    \mathbb{E}\!\left[\sum_{i\in A}c_i(\pi)\right]
    \le
    \frac{q^2(\lambda+1)}{q-1}
    \frac{1-e^{-\lambda}}{1-qe^{-\lambda}}
    \mathrm{OPT}_{\mathrm{MS}}.
\]
Optimizing the two parameters gives a factor of $12.584772\ldots$; in particular, MS-FAS admits a randomized polynomial-time $12.585$-approximation in expectation via this approach.
\end{theorem}

\begin{proof}
By \cref{lem:ms-phase-bucket-cost} and \eqref{eq:ms-phase-conversion},
\[
\begin{aligned}
    \mathbb{E}\!\left[\sum_i c_i(\pi)\right]
    &\le
    (\lambda+1)\frac{q}{q-1}
    \sum_i\mathbb{E}[B_i]\\
    &\le
    (\lambda+1)\frac{q}{q-1}
    \frac{1-e^{-\lambda}}{1-qe^{-\lambda}}
    \mathrm{LP}.
\end{aligned}
\]
Applying \cref{lem:ms-phase-lp} proves the stated ratio.

For fixed $\lambda$, differentiating with respect to $q$ gives $q^*(\lambda)=2/(1+e^{-\lambda})$, which reduces the ratio to $4(\lambda+1)/(1-e^{-\lambda})$. The latter is minimized when $e^\lambda=\lambda+2$. Its unique admissible solution is $\lambda^*\approx1.146193$, giving $q^*\approx1.517630$ and factor $4(\lambda^*+2)\approx12.584772$. For example, the concrete choice $q=1.52$ and $\lambda=1.146$ already gives a factor below $12.585$.
\end{proof}

\section{Attainment of the Threshold-LP Infimum}\label{app:infimum_attainable}
For any feasible solution, we may
set $X_j(t)=1$ for every $t\ge P$ and replace the uncovered
variables by their pointwise-minimal feasible values. These
modifications preserve feasibility and do not increase the
objective. Hence there exists a minimizing sequence
$\{(X^{(r)},u^{(r)})\}_{r\ge1}$ satisfying
\[
X_j^{(r)}(t)=1
\qquad
\text{for every }t\ge P,
\]
and
\[
u_i^{(r)}(\tau)
=
\max\left\{
0,\,
1-\sum_{j\in F}X_j^{(r)}(\tau/d_{ij})
\right\}.
\]

By Helly's selection theorem and the finiteness of $F$, after
passing to a common subsequence, $X_j^{(r)}$ converges at
every continuity point of a nondecreasing limit function
$X_j$, for every $j\in F$. We take the right-continuous
modification of each limit on $[0,P)$ and set
$X_j(t)=1$ for every $t\ge P$. The processing-time,
monotonicity, and eventual-completion constraints are
preserved.

Since the finitely many limit functions have only countably
many discontinuities in total, their common continuity points
are dense. For any $t<P$, choose common continuity points
$s_k\downarrow t$. Then
\[
\sum_jp_jX_j(s_k)
=
\lim_{r\to\infty}
\sum_jp_jX_j^{(r)}(s_k)
\le s_k.
\]
By right-continuity,
\[
\sum_jp_jX_j(t)\le t.
\]
For $t\ge P$, the capacity constraint follows from
\[
\sum_jp_jX_j(t)=\sum_jp_j=P\le t.
\]

Define the uncovered curve associated with the limit profile
by
\[
u_i(\tau)
=
\max\left\{
0,\,
1-\sum_{j\in F}X_j(\tau/d_{ij})
\right\}.
\]
The threshold-covering constraints hold by construction.

For almost every $\tau$, each $\tau/d_{ij}$ is a continuity
point of $X_j$. Hence
\[
X_j^{(r)}(\tau/d_{ij})
\longrightarrow
X_j(\tau/d_{ij})
\qquad
\text{for every }j,
\]
and consequently
\[
u_i^{(r)}(\tau)\longrightarrow u_i(\tau)
\qquad
\text{for almost every }\tau.
\]
Moreover,
\[
0\le u_i^{(r)}(\tau)\le1,
\]
and all these curves vanish for
\[
\tau\ge P\min_jd_{ij}.
\]
Dominated convergence therefore yields
\[
\int_0^\infty u_i^{(r)}(\tau)\,d\tau
\longrightarrow
\int_0^\infty u_i(\tau)\,d\tau.
\]
Summing over the finitely many agents shows that the
objective value of $(X,u)$ equals the threshold-LP
infimum. Hence the infimum is attained.

\section{Discretization of the Min-Sum Algorithm}\label{app:discretization}
\subsection{Overview}

The main text analyzes an idealized continuous-time LP.  This appendix shows how
to obtain a finite polynomial-size LP and an implementable rounding algorithm.
The goal is to prove that, for every $\eta>0$, the continuous guarantee becomes $ 3+2\sqrt2+\eta$ with a sufficiently fine finite grid.

The appendix does not reprove the kernel analysis.  Instead, it embeds the finite
LP solution into the continuous framework as a step function on the grid interval.  Once this embedding
is verified, the three main-text lemmas apply to the step-function solution: the  load bound (\cref{lem:load}), the tentative-cost bound (\cref{lem:tentative}), and the conversion bound (\cref{lem:conversion}).

The only new work is to define the finite LP, prove that its step-function
extension is feasible for the continuous analysis, show that the transformed rounding functions \(Z_j^\delta\) are continuous (and hence that the tentative times have no atoms, allowing the conversion lemma to apply), and show that discretizing an
optimal schedule increases the objective by at most a factor $1+\delta$.

\subsection{The geometric grid}

Fix a grid ratio $q=1+\delta>1$.  Let
\[
  p_{\min}=\min_j p_j,
  \qquad
  P=\sum_j p_j.
\]
Define grid times
\[
  t_r=p_{\min}q^r,
  \qquad r=0,1,\ldots,R,
\]
where $R$ is the smallest index such that $t_R\ge P$.
The number of grid points is
\[
  R+1=O\!\left(\frac{1}{\delta}\log\frac{P}{p_{\min}}\right).
\]

This grid is only a numerical representation of the continuous kernel algorithm.
It is not the earlier phase-wise rounding scheme\footnote{
In the phase-wise rounding scheme, a geometric time bucket is an actual rounding phase: phase r may contribute load \(\Theta(t_r)\), so the accumulated load before \(t_r\) is
\(\Theta(\sum_{a<r}t_a)=\Theta(t_r/(q-1))\), which blows up as \(q\to1\). In the kernel discretization, interval \([t_r,t_{r+1})\) contributes only its
logarithmic width \(\log q\), so the accumulated kernel load is
\(\Theta((\log q)\sum_{a<r}t_a)=\Theta((\log q)/(q-1)\cdot t_r)=\Theta(t_r)\), since
\(\log q/(q-1)\to1\). Thus refining the grid does not create the phase-accumulation
loss.}.  The distinction is important:
in the kernel discretization, a grid interval contributes weight $\int_{t_r}^{t_{r+1}}\frac{ds}{s}=\log q$, which tends to zero as $q\to1$.  Hence refining the grid does not create
an accumulation blow-up.

\subsection{Finite LP}

For each facility $j$ and grid time $t_r$, the finite LP has variables $X_{j,r}$ representing $X_j(t_r)$. We impose
\begin{align*}
  X_{j,r}&=0 &&\text{if } t_r<p_j,\\
  X_{j,r}&\le X_{j,r+1} &&\forall j,r,\\
  X_{j,R}&=1 &&\forall j,\\
  \sum_j p_jX_{j,r}&\le t_r &&\forall r.
\end{align*}

Define the finite threshold set
\[
  \Theta_i=\{0\}\cup\{d_{ij}t_r:j\in F,\ r=0,\ldots,R\}.
\]
Let
\[
  0=\theta_{i,0}<\theta_{i,1}<\cdots<\theta_{i,M_i}
\]
be the sorted distinct values of $\Theta_i$.  On the interval
$[\theta_{i,a},\theta_{i,a+1})$, the step-function 
$X_j^\delta(\tau/d_{ij})$ stays constant for every $j$.  Therefore one uncovered
variable per interval is sufficient; denote it by $u_{i,a}$ for interval $[\theta_{i,a},\theta_{i,a+1})$ .

For triple $(i,j,a)$, define
\[r(i,j,a)
:=
\max\Bigl(
\{r:t_r\le\theta_{i,a}/d_{ij}\}\cup\{-1\}
\Bigr),\]
For notational convenience, set $X_{j,-1}:=0$.
Thus $r(i,j,a)$ is the latest grid index at which facility $j$ can give
agent $i$ cost at most $\theta_{i,a}$, with the sentinel value $-1$ used
when no grid time qualifies.

The covering constraint is
\[
  u_{i,a}+\sum_j X_{j,r(i,j,a)}\ge 1
  \qquad \forall i,a.
\]
The finite LP objective is
\[
  \LP_\delta
  =\sum_i\sum_{a=0}^{M_i-1}
  (\theta_{i,a+1}-\theta_{i,a})u_{i,a}.
\]
This is exactly the area under the stepwise uncovered function.  Define
$u_i^\delta(\tau)=u_{i,a}$ on $[\theta_{i,a},\theta_{i,a+1})$, and $u_i^\delta(\tau)=0$ for $\tau\ge \theta_{i,M_i}$. Then
\[
  \sum_{a=0}^{M_i-1}(\theta_{i,a+1}-\theta_{i,a})u_{i,a}
  =\int_0^\infty u_i^\delta(\tau)\,d\tau.
\]

\subsection{Step-function embedding}

Given a feasible finite LP solution, define a step function
\[
  X_j^\delta(t)=
  \begin{cases}
    0, & t<t_0,\\
    X_{j,r}, & t\in[t_r,t_{r+1}),\\
    1, & t\ge t_R.
  \end{cases}
\]
We verify the feasibility assumptions used in the main text.  If
$t\in[t_r,t_{r+1})$, then
\[
  \sum_j p_jX_j^\delta(t)
  =\sum_j p_jX_{j,r}
  \le t_r
  \le t.
\]
Thus the continuous capacity constraint holds.  The constraints $X_{j,r}=0$ for
$t_r<p_j$ imply $X_j^\delta(t)=0$ for $t<p_j$. Finally, $X^\delta_j(t)$ is nondecreasing and eventually reaches 1.

By construction, the finite covering constraints
are precisely the continuous covering constraints for the step functions on each
interval.  Thus $X^\delta$ and $u^\delta$ form a feasible continuous-time LP
solution with objective value $\LP_\delta$.

Also, for fixed $X^\delta$, an optimal LP solution can be taken to satisfy
\[
u^\delta_i(\tau)=\max\left\{0,1-\sum_jX_j^\delta(\tau/d_{ij})\right\},
\]
if $\tau\in[\theta_{i,a},\theta_{i,a+1})$, then $u_i^\delta(\tau)=u_{i,a}=\max\left\{0,1-\sum_jX_{j,r(i,j,a)}\right\}$. 

Similarly, define \[
    g_i^\delta(\tau)=1-u_i^\delta(\tau).
\]
It is easy to see that $g_i^\delta(\tau)$ is nondecreasing and right-continuous, takes values in $[0,1]$, and tends to $1$ as $\tau\to\infty$. Thus, it defines a distribution function on $\mathbb R_{\ge0}$.

Therefore, the step-function embedding satisfies the hypotheses needed for the
load and tentative-cost lemmas from the main text.

\subsection{The finite LP is a near-relaxation}

\begin{lemma}
\label{lem:finite-near-relaxation}
The finite LP satisfies $\LP^*_\delta\le q\,\mathrm{OPT}_{\mathrm{MS}}.$
\end{lemma}

\begin{proof}
Take an optimal integral ordering, and let $C_j$ be the completion time of facility
$j$ in this ordering.  For each facility $j$, let $r_j$ be the smallest index such
that $t_{r_j}\ge C_j$.  Since the grid is geometric, $t_{r_j}\le qC_j.$

Define a finite LP solution by 
\[
  X_{j,r}=\begin{cases}
    0, & r<r_j,\\
    1, & r\ge r_j.
  \end{cases}
\]
If $X_{j,r}=1$, then $C_j\le t_r$. Therefore, the facilities counted at grid time
$t_r$ were all completed by time $t_r$ in the original schedule, and hence
\[
  \sum_j p_jX_{j,r}\le t_r.
\]
So the finite capacity constraints hold.

For agent $i$, let $j_i$ be a facility minimizing $d_{ij}C_j$ in the optimal
ordering.  Then $c_i^*=d_{ij_i}C_{j_i}$.  In the grid-rounded LP solution,
facility $j_i$ is available by time $t_{r_{j_i}}$, so agent $i$ is fully covered by
cost threshold
\[
  d_{ij_i}t_{r_{j_i}}
  \le q\,d_{ij_i}C_{j_i}
  = q c_i^*.
\]
Thus the uncovered integral for agent $i$ is at most $q c_i^*$.  Summing over
agents gives $\LP^*_\delta\le q\mathrm{OPT}_{\mathrm{MS}}$.
\end{proof}

This is the only discretization loss.  Each real completion time is rounded up to
the next grid point, and the geometric grid guarantees a multiplicative loss of at
most $q=1+\delta$.

\subsection{Implementing the rounding}

Apply the same kernel to the step-function solution:
\[
  \widehat Z_j^\delta(t)=\beta\int_0^t\frac{X_j^\delta(s)}{s}\,ds,
  \qquad
  Z_j^\delta(t)=\min\{1,\widehat Z_j^\delta(t)\}.
\]
Although tentative times need not lie on the grid, they are efficiently computable.
For $t\in[t_r,t_{r+1})$,
\[
  \widehat Z_j^\delta(t)
  = \beta\log q\sum_{a<r}X_{j,a}
    +\beta X_{j,r}\log(t/t_r).
\]
Thus $\widehat Z_j^\delta$ is piecewise logarithmic with finitely many pieces.
After sampling $\alpha_j\sim\mathrm{Unif}[0,1]$, we find the first interval
$[t_r,t_{r+1})$ in which $\widehat Z_j^\delta$ crosses $\alpha_j$. 
\begin{itemize}
    \item If
$X_{j,r}>0$, the crossing time is explicitly
\[
  T_j
  =t_r\exp\left(
    \frac{\alpha_j-\beta\log q\sum_{a<r}X_{j,a}}
         {\beta X_{j,r}}
  \right).
\]
\item If \(X_{j,r}=0\), the function is flat on this interval and the interval is
skipped with probability 1, as $\Pr(\alpha_j=\text{that flat value})=0$.   
\end{itemize}
If no crossing occurs before \(t_R\), then \(X_j^\delta(t)=1\) for \(t\ge t_R\), and the same logarithmic formula applies on the tail with \(X_j^\delta(t)=1\)
\footnote{Although $X_j^\delta(t)=1$ for all $t\ge t_R$, it need not be the case that
$Z_j^\delta(t_R)=1$. This does not create an unbounded search. For
$t\ge t_R$, $\widehat Z_j^\delta(t)
=
\widehat Z_j^\delta(t_R)
+
\beta\ln(t/t_R).$ Hence $Z_j^\delta(t)=1$ once $t
=
t_R
\exp\!\left(
\frac{1-\widehat Z_j^\delta(t_R)}{\beta}
\right)
\le
t_Re^{1/\beta}\leq t_Re.$ So $\widehat Z_j^\delta$ reaches 1 by a constant-factor extension beyond $t_R$, it cannot be arbitrarily large. Moreover, if a sampled $\alpha_j$ exceeds
$\widehat Z_j^\delta(t_R)$, the crossing time is computed explicitly as $T_j
=
t_R
\exp\!\left(
\frac{\alpha_j-\widehat Z_j^\delta(t_R)}{\beta}
\right).$}.
Finally, the algorithm orders facilities by increasing \(T_j\).

Hence the rounding step only scans finitely many grid intervals and performs
standard arithmetic operations.  It does not search over all real times.

\subsection{Continuity and applicability of the conversion lemma}

We record the property needed to apply the tentative-to-real conversion lemma.
Although \(X_j^\delta\) is stepwise constant, the transformed function $ \widehat Z_j^\delta(t)$ is continuous: there is no singularity at the origin because
\(X_j^\delta(s)=0\) for \(s<p_j\), and on each grid interval the integral is
logarithmic with matching endpoint values.  Truncating by \(\min\{1,\cdot\}\)
preserves continuity, so \(Z_j^\delta\) is continuous and nondecreasing.

Consequently, if $ T_j=\inf\{t:Z_j^\delta(t)\ge \alpha_j\}$ where $\alpha_j\sim\mathrm{Unif}[0,1]$, then \(T_j\) is non-atomic, that is,  $ \Pr[T_j=t]=Z_j^\delta(t)-Z_j^\delta(t^-)=0\,\forall t.$

Thus ties occur with probability zero, and the tentative-to-real conversion
lemma applies exactly as in the main text proof of \cref{lem:conversion}.

\subsection{Final discretized guarantee}
Take an optimal finite LP solution, and let
$\pi^\delta$ be the ordering obtained by applying kernel
rounding to its step-function embedding. Applying the continuous analysis to this embedding gives
\[
  \E\left[\sum_i c_i(\pi^\delta)\right]
  \le
  \frac{\beta(\beta+1)}{\beta-1}\LP_\delta^*.
\]
By Lemma \ref{lem:finite-near-relaxation},
\[
  \E\left[\sum_i c_i(\pi^\delta)\right]
  \le
  q\cdot\frac{\beta(\beta+1)}{\beta-1}\mathrm{OPT}_{\mathrm{MS}}.
\]
Set $\beta=1+\sqrt2$.  Then the coefficient is
\[
  q(3+2\sqrt2).
\]
Given any $\eta>0$, choose $q=1+\delta$ so that
\[
  (1+\delta)(3+2\sqrt2)\le 3+2\sqrt2+\eta;
\]
for example, it suffices to take
\[
  \delta\le \frac{\eta}{3+2\sqrt2}.
\]
We conclude:

\begin{theorem}
For every fixed $\eta>0$, there is a randomized polynomial-time algorithm with
\[
  \E\left[\sum_i c_i(\pi)\right]
  \le (3+2\sqrt2+\eta)\mathrm{OPT}_{\mathrm{MS}}.
\]
\end{theorem}